\documentclass[aps,pra,twocolumn,amsmath,amssymb,colorlinks=true, citecolor=blue, urlcolor=blue]{revtex4-2}
\usepackage{graphicx}
\usepackage{orcidlink}
\usepackage{amsthm}
\theoremstyle{definition}
\newtheorem{lemma}{Lemma}
\newtheorem{theorem}{Theorem}
\newcommand{\ket}[1]{|#1\rangle}
\newcommand{\bra}[1]{\langle#1|}
\newcommand{\innerprod}[2]{\langle{#1}|{#2}\rangle}
\newcommand{\expct}[3]{\bra{#1}#2\ket{#3}}

\begin{document}

\title{Implementation freedom in non-Hermitian quantum sensing}
\author{Yuan Liu$^{1,2}$\orcidlink{0009-0006-7349-0903}}
\author{Ke-Mi Xu$^{2}$}
\email{xukemi@bit.edu.cn}
\author{Hong-Bo Sun$^{1}$}
\email{hbsun@tsinghua.edu.cn}
\author{Linhan Lin$^{1}$}
\email{linlh2019@mail.tsinghua.edu.cn}
\affiliation{%
$^{1}$State Key Laboratory of Precision Measurement Technology and Instruments, Department of Precision Instrument, Tsinghua University, Beijing 100084, China\\
$^{2}$MIIT Key Laboratory of Complex-field Intelligent Exploration, School of Optics and Photonics, Beijing Institute of Technology, Beijing 100081, China
}
\begin{abstract}
A non-Hermitian quantum sensor is not specified by its Hamiltonian alone: the same Hamiltonian admits different dilations, i.e., unitary evolutions of a larger Hermitian system followed by post-selection, which leave the post-selected state unchanged but yield different success probabilities. For pseudo-Hermitian qubit sensing we show how this freedom bounds the attainable precision. Recording both the post-selected and the discarded branches, the total classical Fisher information satisfies $\mathcal{F}\ge\mathcal{F}_0+(\dot{p}_\mathrm{fail})^2/p_\mathrm{fail}$,  where $\mathcal{F}_0$ is the success-branch contribution and the second term is the information in the parameter-dependent success probability. Recording only post-selected events, the conditional Fisher information obeys $\mathcal{F}_\mathrm{cond}\le p_{\max}\kappa\mathcal{F}_\mathrm{H}$, where $\mathcal{F}_\mathrm{H}$ is the quantum Fisher information of the Hermitian evolution, $p_{\max}$ the largest success probability, and $\kappa$ a metric factor. Implementation freedom thus enters as a designable parameter in non-Hermitian quantum sensing.
\end{abstract}

\maketitle

\begin{figure*}[htbp]
\centering
\includegraphics[width=17.2cm]{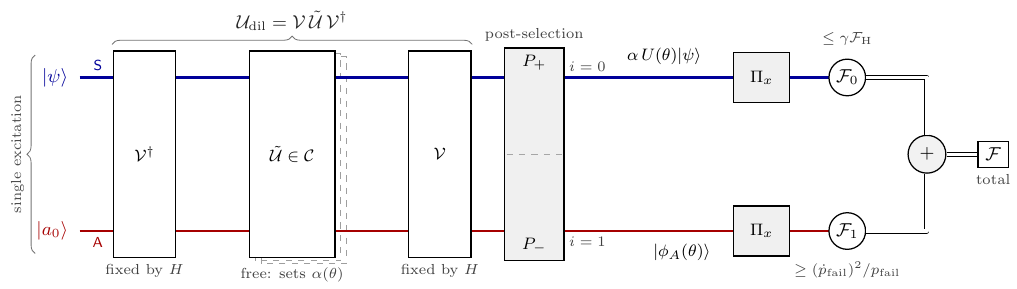}
\caption{%
Circuit diagram of the Naimark dilation $U_\mathrm{dil}=\mathcal{V}\tilde{\mathcal{U}}\mathcal{V}^\dagger$. A single excitation is prepared in a superposition of the system mode (top, blue) and the ancilla mode (bottom, red), with internal states $\ket{\psi}$ and $\ket{a_0}$, respectively, and evolves through three unitary gates ($\mathcal{V}^\dagger,\tilde{\mathcal{U}},\mathcal{V}$). The excitation is then detected and post-selected. For the success branch, the system state evolves as $U(\theta)\ket{\psi}$ up to an amplitude $\alpha$ and is measured in the basis $\Pi_x$, yielding conditional Fisher information $\mathcal{F}_0$. The failure branch still contributes $\mathcal{F}_1$ to the total CFI. The bound~\eqref{eq:lower} is attained when the failure branch is read in the basis of $\ket{\phi_1(\theta_0)}$.}
\label{Figure1}
\end{figure*}

\section{Introduction}
\label{sec:Intro}

Non-Hermitian Hamiltonians have opened a new dimension for precision measurement \cite{Bender98Jul, Bergholtz21RMP, Bender24RMP, Li23NN}. Exceptional points, unbalanced gain and loss, and pseudo-Hermitian operators with real spectra led to proposals for sensors whose response scales as a fractional power of small perturbations \cite{Wiersig14May, Wiersig16PRA, Mostafazadeh02JMathPhys}, and early experiments in several platforms showed strongly enhanced signals \cite{Chen17N, Hodaei17N}. However, this promise has been contested. The mechanisms that enhance the susceptibility also increase the noise \cite{Mortensen18Optica, Duggan22ACSPhotonics, Wang20NC}, and post-selection discards most trials \cite{Combes14PRA, Zeng25PRR}. These effects may cancel out the apparent gain, raising the question of whether non-Hermitian sensors offer a genuine advantage \cite{Langbein18PRA, Chen19NJP, Lau18NC}.

The response enhancement itself is well established. It has been observed in microcavities, laser gyroscopes, and single-spin systems \cite{Chen17N, Hodaei17N, Wu19S, Tang16NPhoton}, and comparable effects appear away from exceptional points \cite{Xiao24Oct}. Whether it translates into precision (characterized by signal-to-noise ratio) depends on the noise: when fluctuations dominate, the enhanced response is contaminated by enhanced noise and the achievable precision is no better than that of a conventional sensor \cite{Langbein18PRA, Mortensen18Optica, Wang20NC, Duggan22ACSPhotonics, Loughlin24Jun, Zheng25Apr}; in contrast, in the technical-noise-limited regime (i.e., the amplified noise is not the main source of noise) the advantage can survive \cite{Wiersig20NC, Loughlin24Jun, Yang26arXiv, Zhang26N}. Moreover, the comparison is benchmark--dependent. With the imaginary part of the Hamiltonian fixed, while an exceptional point can enhance the quantum Fisher information (QFI), moving away from it may enhance the QFI further \cite{Wiersig26RepProgPhys}. From the perspective of quantum mechanics, any non-unitary evolution can be represented as the unitary evolution of a larger closed system (the \emph{dilated system} ) followed by post-selection (the \emph{calibration}) \cite{Gunther08Dec}. Since the QFI of a subsystem cannot exceed that of the whole \cite{Braun18RMP, Pezze18RMP}, a non-Hermitian sensor cannot outperform the corresponding Hermitian one if all the information, including that carried by the environment, is accounted for \cite{Combes14PRA, Ding23Oct, Zeng25PRR}. A covariant formulation on the $\eta$-deformed Hilbert space locates the same bound in the metric structure \cite{Arkhipov26Feb, Wei25arXiv}. Recent analyses also emphasize that the reported precision depends on how it is quantified, and that the post-selection probability must enter any comparison with Hermitian schemes \cite{Naikoo26NJP}.

These theoretical advances, however, concern the full record and the optimal measurement. In genuine quantum experiments, one usually records only the post-selected subset \cite{Wu19S, Tang16NPhoton, Chu20Jan, Xiao19Dec} \footnote{Note that non-Hermitian quantum mechanics is an effective theory \cite{Lee14Apr}, and post-selection is the canonical approach to emulating non-Hermitian dynamics.}. Unlike conventional Hermitian Hamiltonians, a non-Hermitian Hamiltonian is information deficient: it admits different dilations. When used for sensing, parameters to be estimated influence not only the evolution of the success branch, but also the probability of success. Still, no bound has been available on how much information can be extracted from the change of success probability, or on how much precision can be obtained when only post-selected events are recorded. 

In this work we address these issues for generic pseudo-Hermitian qubit sensing. We derive a tight lower bound on the total classical Fisher information (CFI), saturated by a suitable readout of the failure branch, which isolates the information contained in the parameter dependence of the success probability. We then show that the CFI of the success branch (the \emph{conditional CFI}) is upper bounded by $p_{\max}\kappa\mathcal{F}_\mathrm{H}$, with the bound attained by an explicit implementation. Here  $\mathcal{F}_\mathrm{H}$ is the QFI of the corresponding Hermitian evolution; $p_{\max}$ is the largest success probability attainable within the class of calibrated implementations and $\kappa$ is a metric factor. The total CFI is therefore the sum of that lower bound and the information carried by the shape of the failure branch distribution, the latter being bounded by the QFI of the discarded state. The design of the full CFI then reduces to a finite-dimensional optimization. Remarkably, earlier bounds are formulated for the effective QFI of the dilated (Hermitian) system \cite{Ding23Oct, Zeng25PRR, Arkhipov26Feb}, while the present ones refer to the CFI of a calibrated implementation with a fixed readout.

This article is organized as follows. In Sec.~\ref{sec:Naimark} we introduce the Naimark dilation of a pseudo-Hermitian Hamiltonian and show that one Hamiltonian admits a family of calibrated implementations, characterized by the system-ancilla coupling and the associated success probability. In Sec.~\ref{sec:lower} we derive a tight lower bound on the total Fisher information obtained when the failure branch is also recorded. In Sec.~\ref{sec:upper} we treat the post-selection-only setting and bound the conditional Fisher information by $p_{\max}\kappa\mathcal{F}_\mathrm{H}$.  We conclude in Sec.~\ref{sec:Conclusion}. Some technical details are deferred to the Appendices.

\section{Naimark dilation and implementation freedom}
\label{sec:Naimark}

Consider a pseudo-Hermitian Hamiltonian $H(\theta)$ of a two-level system, where $\theta$ is the parameter to be estimated. The time evolution operator $U(\theta) = \mathrm{e}^{-\mathrm{i}H(\theta) t}$ is non-unitary under the standard inner product, i.e., even if $\langle\psi|\psi\rangle=1$, we may have $\langle\psi|U^\dagger U|\psi\rangle\ne1$ (For this reason we do \emph{not} require a state be normalized). Nonetheless, there exists a positive-definite metric operator $\eta$ such that probability conservation can be restored using the $\eta$-inner product \cite{Mostafazadeh02JMathPhys, MOSTAFAZADEH10}, which for two states $\ket{\phi}$ and $\ket{\psi}$ is defined by $\innerprod{\phi}{\psi}_\eta:=\expct{\phi}{\eta}{\psi}$. Factorizing $\eta = S^\dagger S$ with $S$ invertible yields the Hermitian equivalent $h = SHS^{-1}$ of $H$. Physically, the state $\ket{\psi_\mathrm{pH}(t)} \equiv U(t)\ket{\psi}$ is related to a unitarily evolving state $S\ket{\psi}$ by $S\ket{\psi_\mathrm{pH}(t)} = \mathrm{e}^{-\mathrm{i}h t} S\ket{\psi}$. The metric is determined by the biorthogonal eigenvectors $\Psi$ and $\Xi$ of $H$ and $H^\dagger$, $\eta=(\Psi\Psi^\dagger)^{-1}=\Xi\Xi^\dagger$ with $\Xi^\dagger\Psi=\mathbb{I}_2$, up to a positive factor $\eta\to c\eta$. Throughout we fix this factor by $\det\eta=1$, and take $S=S^\dagger=\eta^{1/2}$ \cite{Gunther08Dec}. Thus, up to a transformation by $S$, the dynamics given by a non-Hermitian Hamiltonian $H$ can be reproduced by its Hermitian equivalent $h$, which constitutes the paradigm of Naimark dilation.

To implement $H$ via $h$, the qubit is coupled to an ancillary degree of freedom, and the output is post-selected. Intuitively, since $U$ is not unitary, the probability amplitude that it adds or removes is carried by this ancilla, which we take to be a second mode of the same excitation. The dilated space is $\mathcal{H}_\mathrm{S}\oplus\mathcal{H}_\mathrm{A}\simeq\mathbb{C}^4$ with $\mathcal{H}_\mathrm{S}\simeq\mathcal{H}_\mathrm{A}\simeq\mathbb{C}^2$. The excitation may leave the device in the system mode $\mathsf{S}$, and may return from the ancillary mode $\mathsf{A}$. An unnormalized state $\ket{\iota}$ is written as a direct sum, with $\ket{\psi}$ the system state and $\ket{a_0}$ the ancilla state:
\begin{equation}
  \ket{\iota}=\ket{\psi}\oplus\ket{a_0},\qquad
  \|\ket{\iota}\|^2=\|\ket{\psi}\|^2+\|\ket{a_0}\|^2 .
\label{eq:iota}
\end{equation}

The projector $P_+ = \mathbb{I}_2\oplus 0$ selects the events in which the excitation is detected in the system mode $\mathsf{S}$, and $P_-=\mathbb{I}_4-P_+=0\oplus\mathbb{I}_2$ in the ancillary mode $\mathsf{A}$. The two modes are mixed by
\begin{equation}
  \mathcal{V} = f\begin{pmatrix} S^{-1} & S \\ S & -S^{-1} \end{pmatrix},
\label{eq:V}
\end{equation}
where $f$ is fixed by unitarity $f^2(S^{-2}+S^2)=\mathbb{I}_2$. The internal evolution in both modes is generated by $\mathcal{U}_0(t)=\mathrm{e}^{-\mathrm{i}h t} \oplus \mathrm{e}^{-\mathrm{i}h t}$, and the whole dilated evolution is $\mathcal{U}(t) = \mathcal{V}\mathcal{U}_0(t) \mathcal{V}^\dagger$. A direct calculation gives
\begin{lemma}
\label{lem:ideal}
For every $\ket{\psi}$,
\begin{equation}
  P_+\mathcal{U}(t)\bigl(\ket{\psi}\oplus\eta\ket{\psi}\bigr)=U(\theta)\ket{\psi}.
  \label{eq:ideal}
\end{equation}
\end{lemma}

\begin{proof}
Let $u_t=\mathrm{e}^{-\mathrm{i}ht}=SUS^{-1}$, so that $S^{-1}u_t=US^{-1}$ and $u_tS=SU$. Applying $\mathcal{V}$ to $\ket{\psi}\oplus\eta\ket{\psi}$ gives the two blocks
\begin{equation}
\begin{aligned}
  f\bigl(S^{-1}+S\eta\bigr)\ket{\psi} &=f\bigl(S^{-1}+S^3\bigr)\ket{\psi},\\
  f\bigl(S-S^{-1}\eta\bigr)\ket{\psi}&=0.
\end{aligned}
\end{equation}
Since the second block vanishes, $\mathcal{U}_0(t)$ acts only in the first one. Applying $\mathcal{V}$ again, the first block is given by
\begin{equation}
\begin{aligned}
  fS^{-1}\cdot f u_t\bigl(S^{-1}+S^3\bigr)\ket{\psi}
  &=f^2 U S^{-1}\bigl(S^{-1}+S^3\bigr)\ket{\psi}\\
  &=f^2 U\bigl(S^{-2}+S^2\bigr)\ket{\psi}\\
  &=U\ket{\psi}.
\end{aligned}
\end{equation}
This is the projection $P_+$ of Eq.~\eqref{eq:ideal}.
\end{proof}

Eq.~\eqref{eq:ideal} states that the reference amplitude $\eta\ket{\psi}$ in $\mathsf{A}$ is the one for which the two paths through $\mathcal{V}$ interfere in $\mathsf{S}$ to give exactly the non-Hermitian evolution, with no reduction of amplitude. Thus, if the ancilla is prepared in $\eta\ket{\psi}$, then projecting onto the system $\mathsf{S}$ yields exactly $U(\theta)\ket{\psi}$. One can therefore obtain the effective non-Hermitian dynamics. However, the requirement that the projected state equals $U(\theta)\ket{\psi}$ is unnecessary, but can be relaxed up to an complex amplitude $\alpha(\theta)$. Consequently, the dilation is not unique. The state $\ket{a_0}$ prepared in $\mathsf{A}$ becomes a free parameter: its norm sets the weight of that mode and, as shown below, the largest attainable success probability.
 
A dilation is a unitary on $\mathbb{C}^4$, and different dilations of the same non-Hermitian Hamiltonian $H$ differ in how the two modes are coupled. To separate devices that realize $H$ from devices that merely reproduce one prepared output, we require the action on the system mode to be the same for every input internal state. A generic implementation has the form $U_\mathrm{dil}=\mathcal{V}\tilde{\mathcal{U}}\mathcal{V}^\dagger$ with $\tilde{\mathcal{U}}\in\mathrm{U}(4)$; the ideal dilation $\mathcal{U}(t)=\mathcal{V}\mathcal{U}_0(t)\mathcal{V}^\dagger$ corresponds to $\tilde{\mathcal{U}}=\mathcal{U}_0(t)$, so $\tilde{\mathcal{U}}$ collects the freedom left by $\mathcal{V}$. In the frame where $\mathcal{V}$ is absorbed into the basis (the $\mathcal{V}$ frame), and with $\mathcal{X}:=\mathcal{V}^\dagger P_+\mathcal{V}$ the projector onto the system mode, the requirement reads
\begin{equation}
  \mathcal{X}\tilde{\mathcal{U}}\mathcal{X}=\mathcal{X}\mathcal{U}_0\mathcal{X}, \quad \mathcal{X}^2=\mathcal{X}=\mathcal{X}^\dagger,
\end{equation}
i.e., $\tilde{\mathcal{U}}$ and $\mathcal{U}_0$ act identically on the system-mode subspace. The class of implementations is
\begin{equation}
  \mathcal{C}=\bigl\{U_\mathrm{dil}=\mathcal{V}\tilde{\mathcal{U}}\mathcal{V}^\dagger
  \mid \tilde{\mathcal{U}}\in\mathrm{U}(4),\;
  \mathcal{X}\tilde{\mathcal{U}}\mathcal{X}=\mathcal{X}\mathcal{U}_0\mathcal{X}\bigr\}.
\label{eq:class}
\end{equation}
The freedom that remains is the coupling between the two modes \footnote{If the condition were required only for the prepared input $\ket{\iota}$ rather than for every input state, a unitary that maps $\ket{\iota}$ onto $\ket{u}\oplus0$ with $\ket{u}=U\ket{\psi}/\|U\ket{\psi}\|$ would give $p_\mathrm{suc}=1$. The condition thus selects the devices that realize $H$ from those that reproduce a single calibrated output.}. The \emph{calibration condition} is imposed on the post-selected state of the prepared input,
\begin{equation}
P_+ U_\mathrm{dil}(\theta)\ket{\iota} = \alpha(\theta) U(\theta)\ket{\psi}, \quad \alpha(\theta)\in\mathbb{C},
\label{eq:calib}
\end{equation}
i.e., the success branch produces the dynamics given by the non-Hermitian Hamiltonian, up to a complex amplitude that rescales the success probability. We refer to $U_\mathrm{dil}\in\mathcal{C}$ as a calibrated implementation if Eq.~\eqref{eq:calib} holds. The success probability is
\begin{equation}
  p_\mathrm{suc}=\frac{\|P_+U_\mathrm{dil}(\theta)\ket{\iota}\|^2}{\|\ket{\iota}\|^2} =|\alpha|^2 n(\theta),\;
  n(\theta)\equiv\frac{\|U(\theta)\ket{\psi}\|^2}{\|\ket{\psi}\oplus\ket{a_0}\|^2}.
\label{eq:pW}
\end{equation}
The complementary probability is $p_\mathrm{fail}=1-p_\mathrm{suc}$, since $\{P_+,P_-\}$ is a complete projective measurement and $U_\mathrm{dil}$ is unitary. The unitary $\tilde{\mathcal{U}}$ sets the amplitude $\alpha$ and hence $p_\mathrm{suc}$, but leaves the post-selected state unchanged. The discarded events are not constrained by calibration, so their statistics depend on the measurement performed on the ancilla mode $\mathsf{A}$. These two freedoms are optimized in turn below.

\section{The lower bound}
\label{sec:lower}

We begin by analyzing the total CFI extracted from the full measurement record of both branches, assuming the internal qubit is eventually measured in a fixed basis $\{\Pi_x\}$ in either mode. The joint probability is
\begin{equation}
  p(i,x|\theta) = \frac{\expct{\iota}{U_\mathrm{dil}^\dagger P_i\Pi_xP_iU_\mathrm{dil}}{\iota}}{\innerprod{\iota}{\iota}},\quad i=0,1,
\end{equation}
with $P_0=P_+$ and $P_1=P_-$, and $\Pi_x$ acting on the corresponding mode. The CFI splits as \cite{Combes14PRA} $\mathcal{F} = \mathcal{F}_0 + \mathcal{F}_1$, where $\mathcal{F}_0$ collects the $i=0$ part and $\mathcal{F}_1 = \sum_{x} (\dot{p}_x)^2/p_x$ with $p_x \equiv p(1,x|\theta)$. A dot denotes the derivative with respect to $\theta$. With Eq.~\eqref{eq:calib} the probabilities for the two branches read
\begin{equation}
  p(0,x|\theta)=\frac{|\alpha|^2\|\Pi_x U\ket{\psi}\|^2}{\|\ket{\iota}\|^2},\quad
  p(1,x|\theta)=\frac{\|\Pi_x\ket{\phi_A}\|^2}{\|\ket{\iota}\|^2},
\label{eq:branches}
\end{equation}
where $\ket{\phi_A}:=(P_-U_\mathrm{dil})\ket{\iota}$ is the (unnormalized) state of the failure branch. The probability of this branch is $p_\mathrm{fail}=\sum_x p(1,x|\theta)$. With $\ket{\phi_1}=\ket{\phi_A}/\|\ket{\phi_A}\|$ one has $\|\ket{\phi_A}\|^2=p_\mathrm{fail}\|\ket{\iota}\|^2$ and $p(1,x|\theta)=p_\mathrm{fail}\lambda_x$, where $\lambda_x=\|\Pi_x\ket{\phi_1}\|^2$ is the shape of the discarded distribution.

Since $p_\mathrm{fail}=1-|\alpha|^2n(\theta)$ depends on $\theta$, the failure branch contributes to the CFI whenever $\dot{p}_\mathrm{fail}\neq0$. It vanishes only if every $\dot{p}_x$ vanishes, which in particular makes the success probability stationary at the operating point. That the outcome of the post-selection is itself informative is known from post-selected metrology \cite{Combes14PRA, Zeng25PRR}; the following theorem fixes the minimum of that contribution.

\begin{theorem}[Tight lower bound]
\label{thm:lower}
Let $p_\mathrm{fail}(\theta)$ be positive in a neighbourhood of the operating point $\theta_0$, and let the record consist of the branch label together with the outcome $x$ of the fixed readout $\{\Pi_x\}$ applied in both branches. The failure-branch term then satisfies $\mathcal{F}_1\ge(\dot{p}_\mathrm{fail})^2/p_\mathrm{fail}$, and
\begin{equation}
  \mathcal{F} = \mathcal{F}_0 + \mathcal{F}_1
  \ge \mathcal{F}_0 + \frac{(\dot{p}_\mathrm{fail})^2}{p_\mathrm{fail}},
\label{eq:lower}
\end{equation}
where $\mathcal{F}_0$ is the contribution of the success branch. Equality holds if and only if $\dot{p}_x = (\dot{p}_\mathrm{fail}/p_\mathrm{fail}) p_x$ for every outcome of nonzero probability, i.e., if and only if the shape of the discarded distribution is stationary at $\theta_0$. The bound on $\mathcal{F}_1$ is attained for the readout in the basis of $\ket{\phi_1(\theta_0)}$, which makes $\mathcal{F}_1$ equal its minimum over readout bases.
\end{theorem}

\begin{proof}
Write $p_x = p_\mathrm{fail}\lambda_x$ with $\sum_x \lambda_x = 1$ and $\lambda_x\ge0$, so that $\dot{p}_x = \dot{p}_\mathrm{fail}\lambda_x + p_\mathrm{fail}\dot{\lambda}_x$. An outcome with $\lambda_x(\theta_0)=0$ has $\dot{\lambda}_x(\theta_0)=0$, since $\lambda_x$ has a minimum there. It contributes to neither sum below. For the retained outcomes the cross term cancels, $\sum_{x:\,\lambda_x>0}\dot{\lambda}_x=\partial_\theta\sum_x \lambda_x=0$, and
\begin{equation}
  \mathcal{F}_1 = \sum_{x:\,p_x>0} \frac{\dot{p}_x^2}{p_x}
  = \frac{(\dot{p}_\mathrm{fail})^2}{p_\mathrm{fail}}
  + p_\mathrm{fail}\sum_{x:\,\lambda_x>0} \frac{\dot{\lambda}_x^2}{\lambda_x}.
\label{eq:split}
\end{equation}
The last term is non-negative, and it vanishes if and only if $\dot{\lambda}_x=0$ for every outcome with $\lambda_x>0$. Since $\dot{p}_x/p_x=\dot{p}_\mathrm{fail}/p_\mathrm{fail}+\dot{\lambda}_x/\lambda_x$, this is the equality condition stated in the theorem. For the readout with $\Pi_0=\ket{\phi_1(\theta_0)}\bra{\phi_1(\theta_0)}$ the retained shape is $\lambda_0(\theta)=|\innerprod{\phi_1(\theta_0)}{\phi_1(\theta)}|^2$, which is maximal at $\theta_0$, so $\dot{\lambda}_0(\theta_0)=0$; the complementary outcome has $\lambda_1(\theta_0)=0$. Eq.~\eqref{eq:split} then gives $\mathcal{F}_1=(\dot{p}_\mathrm{fail})^2/p_\mathrm{fail}$, and no readout gives less.
\end{proof}

Eq.~\eqref{eq:split} separates the two ways in which the failure branch enters the record. The first term is carried by the branch probability alone and is present whatever the discarded state. The second is the information in its shape and disappears when that shape is stationary. With $p_\mathrm{suc}=|\alpha|^2n$, we have
\begin{equation}
  \frac{(\dot{p}_\mathrm{fail})^2}{p_\mathrm{fail}}
  = \frac{p_\mathrm{suc}^2}{1-p_\mathrm{suc}}
  \bigl(\partial_\theta\ln|\alpha|^2+\partial_\theta\ln n\bigr)^2,
\end{equation}
where $\partial_\theta\ln n$ is fixed by $H$ and by the preparation of the two modes, while $\partial_\theta\ln|\alpha|^2$ is the logarithmic derivative of the calibration amplitude. The gain factor $|\alpha|^2$ is not a free function of $\theta$: once the implementation is fixed, $\alpha(\theta)$ is determined by Eq.~\eqref{eq:calib}. The term $(\dot{p}_\mathrm{fail})^2/p_\mathrm{fail}$ in Eq.~\eqref{eq:lower} is therefore not fixed by $H$ alone. It varies across the implementations in $\mathcal{C}$ through the function $\alpha(\theta)$. 

\section{Conditional upper bound}
\label{sec:upper}

We now address the scenario where one has access only to the successfully post-selected events. In such a restricted setting the relevant figure of merit is the conditional Fisher information
\begin{equation}
  \mathcal{F}_\mathrm{cond} = p_\mathrm{suc}(\theta)\mathcal{F}_\mathrm{sel}(\theta),
\label{eq:Fcond}
\end{equation}
where $p_\mathrm{suc}$ is the per-trial success probability and $\mathcal{F}_\mathrm{sel}$ is the QFI of the normalized post-selected system state $\ket{\psi_\mathrm{sel}}$. Because $\ket{\psi_\mathrm{sel}} = U\ket{\psi}/\|U\ket{\psi}\|$ is fixed by calibration, $\mathcal{F}_\mathrm{sel}$ does not depend on the unitary $\tilde{\mathcal{U}}$. Maximizing $\mathcal{F}_\mathrm{cond}$ reduces to maximizing $p_\mathrm{suc}$ under the calibration constraint. In what follows we analyze the dependence of $p_\mathrm{suc}$ on the implementation.

We work in the ``$\mathcal V$-frame'' obtained by absorbing the reference basis change $\mathcal V$ into the choice of basis, so that $\mathcal V$ is represented by the identity while the internal evolution remains $\mathcal U_0$ and the implementation freedom enters only through $\tilde{\mathcal U}$. The initial state transforms as $\ket{\chi} = \mathcal{V}^\dagger(\ket{\psi}\oplus\ket{a_0})$. The vector that the calibration asks for is generated from the reference amplitude of Eq.~\eqref{eq:ideal}, $\ket{\chi_\eta} = \mathcal{V}^\dagger(\ket{\psi}\oplus\eta\ket{\psi})$. Note that $\mathcal{X} = \mathcal{V}^\dagger P_+ \mathcal{V}$ is a projection operator on the dilated space whose range $\mathcal{K}=\mathcal{V}^\dagger(\mathcal{H}_\mathrm{S}\oplus0)$ is the transformed system sector. Since $\mathcal{X}$ has rank two, Eq.~\eqref{eq:class} constrains only the block of $\tilde{\mathcal{U}}$ that maps $\mathcal{K}$ to itself; the remaining blocks are free up to unitarity. Decompose $\ket{\chi} = \ket{\chi^\parallel} + \ket{\chi^\perp}$ where $\ket{\chi^\parallel}=\mathcal{X}\ket{\chi}\in\mathcal{K}$ and $\ket{\chi^\perp}=(\mathbb{I}_4-\mathcal{X})\ket{\chi}\in\mathcal{K}^\perp$; we have

\begin{lemma}
\label{lem:norm}
For every $\ket{a_0}$,
\begin{equation}
  \ket{\chi^\parallel}=\mathcal{V}^\dagger(\ket{\psi}\oplus0), \quad \ket{\chi^\perp}=\mathcal{V}^\dagger(0\oplus\ket{a_0}),
\label{eq:chisplit}
\end{equation}
and consequently $\|\ket{\chi^\perp}\|=\|\ket{a_0}\|$.
\end{lemma}

\begin{proof}
Since $\mathcal{V}\mathcal{V}^\dagger=\mathbb{I}_4$,
$\ket{\chi^\parallel}=\mathcal{V}^\dagger P_+\mathcal{V}\mathcal{V}^\dagger(\ket{\psi}\oplus\ket{a_0})=\mathcal{V}^\dagger P_+(\ket{\psi}\oplus\ket{a_0})=\mathcal{V}^\dagger(\ket{\psi}\oplus0)$.
The second relation follows by subtraction, and its norm from $\|\ket{\chi}\|^2=\|\ket{\psi}\|^2+\|\ket{a_0}\|^2$.
\end{proof}

Apply $\mathcal{V}^\dagger$ to Eq.~\eqref{eq:calib}. With $\ket{\chi}=\mathcal{V}^\dagger\ket{\iota}$ and $\ket{\chi_\eta}=\mathcal{V}^\dagger(\ket{\psi}\oplus\eta\ket{\psi})$, the left-hand-side and right-hand-side of Eq.~\eqref{eq:calib} reduce to
\begin{equation}
  \mathcal{V}^\dagger P_+U_\mathrm{dil}\ket{\iota}
  =\mathcal{V}^\dagger P_+\mathcal{V}\tilde{\mathcal{U}}\mathcal{V}^\dagger\ket{\iota}
  =\mathcal{X}\tilde{\mathcal{U}}\ket{\chi},
\end{equation}
\begin{equation}
\begin{aligned}
  \alpha\mathcal{V}^\dagger U\ket{\psi}
  &=\alpha\mathcal{V}^\dagger P_+\mathcal{U}(t)\bigl(\ket{\psi}\oplus\eta\ket{\psi}\bigr)\\
  &=\alpha\mathcal{V}^\dagger P_+\mathcal{VV}^\dagger\mathcal{U}(t)\mathcal{VV}^\dagger\bigl(\ket{\psi}\oplus\eta\ket{\psi}\bigr)\\
  &=\alpha\mathcal{X}\mathcal{U}_0\ket{\chi_\eta}.
\end{aligned}
\end{equation}
Lemma~\ref{lem:ideal} is used in the second equality. The calibration condition therefore becomes
\begin{equation}
  \mathcal{X}\tilde{\mathcal{U}} \ket{\chi} = \alpha\mathcal{X}\mathcal{U}_0 \ket{\chi_\eta}.
\label{eq:cal_vec}
\end{equation}
From the constraint of \eqref{eq:class}, the block $\mathcal{X}\tilde{\mathcal{U}}\mathcal{X}$ is the same for every implementation in $\mathcal{C}$ and equals $\mathcal{X}\mathcal{U}_0\mathcal{X}$. Hence
\begin{equation}\label{eq:v0w}
  \mathcal{X}\tilde{\mathcal{U}}\ket{\chi} = \mathcal{X}\mathcal{U}_0 \ket{\chi^\parallel} + \mathcal{X}\tilde{\mathcal{U}} \ket{\chi^\perp} =: \boldsymbol{v}_0 + \boldsymbol{w}.
\end{equation}
By Lemma~\ref{lem:norm} the fixed vector in Eq.~\eqref{eq:v0w} is $\boldsymbol{v}_0=\mathcal{X}\mathcal{U}_0\mathcal{V}^\dagger(\ket{\psi}\oplus0)$, independent of $\ket{a_0}$, and the adjustable vector is built from $\ket{\chi^\perp}\propto\ket{a_0}$. The preparation therefore enters only through the norm $\|\ket{a_0}\|$. Defining the target vector $\boldsymbol{v}_\mathrm{tar} := \mathcal{X}\mathcal{U}_0\ket{\chi_\eta}$, the calibration condition reduces to the vector equation
\begin{equation}
  \boldsymbol{v}_0 + \boldsymbol{w} = \alpha\boldsymbol{v}_\mathrm{tar}.
\label{eq:vec}
\end{equation}
Since $\|\boldsymbol{v}_0+\boldsymbol{w}\|^2=|\alpha|^2\|\boldsymbol{v}_\mathrm{tar}\|^2$, the success probability reads $p_\mathrm{suc}=|\alpha|^2\|\boldsymbol{v}_\mathrm{tar}\|^2/\|\ket{\chi}\|^2$.

To characterize the set of attainable $\boldsymbol{w}$, we employ the cosine-sine (CS) decomposition of $\tilde{\mathcal{U}}$ in the $\mathcal{K}\oplus\mathcal{K}^\perp$ basis \cite{Paige94}. There exist unitaries $\mathcal{V}_1,\mathcal{W}_1\in\mathrm{U}(2)$ and diagonal matrices $C=\operatorname{diag}(c_1,c_2)$, $\Sigma=\operatorname{diag}(s_1,s_2)$ with $c_i^2+s_i^2=1$ such that
\begin{equation}
\begin{aligned}
    \tilde{\mathcal{U}} &= 
  \begin{pmatrix} \mathcal{V}_1 & 0 \\ 0 & \mathcal{V}_2 \end{pmatrix}
  \begin{pmatrix} C & -\Sigma \\ \Sigma & C \end{pmatrix}
  \begin{pmatrix} \mathcal{W}_1^\dagger & 0 \\ 0 & \mathcal{W}_2^\dagger \end{pmatrix}\\
  &=\begin{pmatrix} \mathcal{V}_1C\mathcal{W}_1^\dagger & -\mathcal{V}_1\Sigma\mathcal{W}_2^\dagger \\ \mathcal{V}_2\Sigma\mathcal{W}_1^\dagger & \mathcal{V}_2C\mathcal{W}_2^\dagger \end{pmatrix}.
\end{aligned}
\label{eq:CS2}
\end{equation}
The upper-left block is $\mathcal{V}_1 C \mathcal{W}_1^\dagger$ and is fixed by Eq.~\eqref{eq:class}, so the singular values $c_i$ and the product $\mathcal{V}_1\mathcal{W}_1^\dagger$ are determined by the dynamics. The block that maps $\mathcal{K}^\perp$ into $\mathcal{K}$ is $-\mathcal{V}_1\Sigma\mathcal{W}_2^\dagger$, where $\mathcal{W}_2$ is the free unitary on $\mathcal{K}^\perp$. The unitary $\mathcal{V}_2$ rotates only the failure output and can be absorbed into the choice of $\{\Pi_x\}$, so we set $\mathcal{V}_2=\mathbb{I}$. The leakage strengths $s_i = \sqrt{1-c_i^2}$ measure how strongly the non-unitarity couples the two sectors. The vector $\boldsymbol{w}$ can then be written as $\boldsymbol{w} = -\mathcal{V}_1\Sigma\boldsymbol{y}$ with $\boldsymbol{y} = \mathcal{W}_2^\dagger \ket{\chi^\perp}$ having fixed norm $\|\ket{\chi^\perp}\|$. Consequently, the set of all attainable $\boldsymbol{w}$ is the ellipsoid
\begin{equation}
\mathcal{A} = \{\boldsymbol{w}\in\mathcal{K} \mid \boldsymbol{w}^\dagger\boldsymbol{M}\boldsymbol{w} = \|\ket{\chi^\perp}\|^2\},
\label{eq:ellipsoid}
\end{equation}
where $\boldsymbol{M} = \mathcal{V}_1\Sigma^{-2}\mathcal{V}_1^\dagger$ (pseudoinverse on the support of $\Sigma$). The semi-axes of this ellipsoid are $s_i\|\ket{\chi^\perp}\|$. When the non-Hermitian loss weakens ($s_i\to 0$), the ellipsoid shrinks and calibration may become impossible for the chosen preparation.

\begin{figure}[htpb]
\centering
\includegraphics[width=8.6cm]{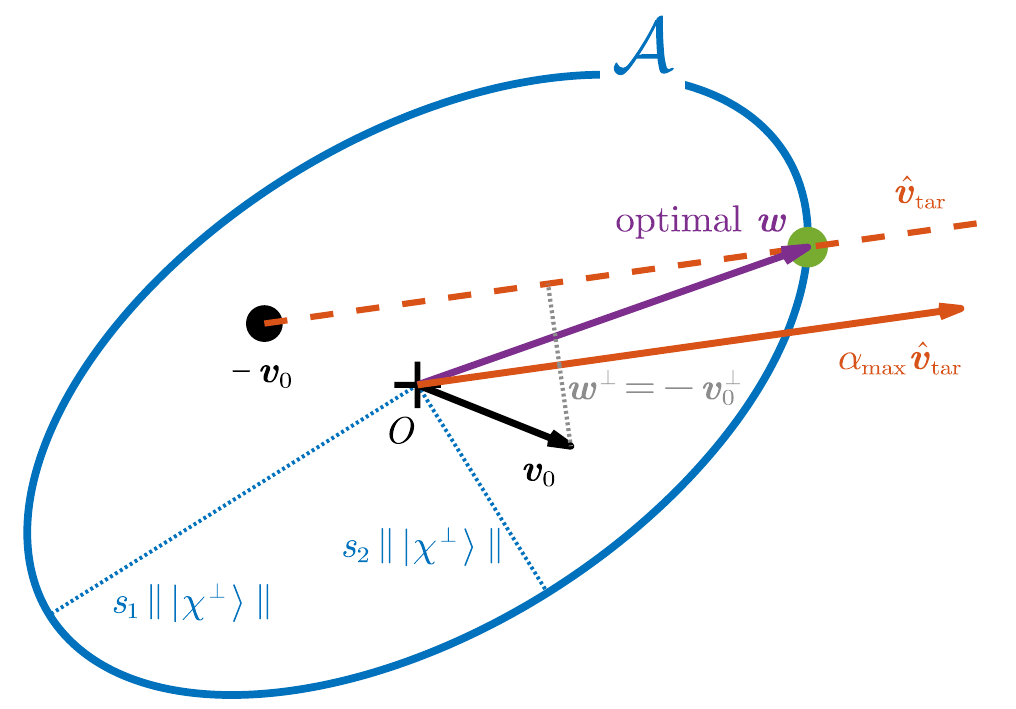}
\caption{Geometric picture of the optimization over implementations. The admissible set forms an ellipsoid whose principal axes scale with the leakage strengths $s_i$. The calibration condition defines a ray from $-\boldsymbol{v}_0$ along $\boldsymbol{v}_\mathrm{tar}$; its intersection with the ellipsoid determines the achievable success amplitude. A smaller $s_i$ shrinks the ellipsoid, potentially ruling out calibration for a given ancilla preparation.}
\label{Figure2}
\end{figure}

The preparation enters this geometry only through its norm. Since $P_+\mathcal{V}\mathcal{V}^\dagger(\ket{\psi}\oplus\ket{a_0})=(\ket{\psi},0)$, one has $\mathcal{X}\ket{\chi}=\mathcal{V}^\dagger(\ket{\psi}\oplus0)$ independent of $\ket{a_0}$, and $\|\ket{\chi^\perp}\|^2=\|\ket{\iota}\|^2-\|\ket{\psi}\|^2=\|\ket{a_0}\|^2$. As $\mathcal{W}_2$ can rotate $\ket{\chi^\perp}$ to any direction of $\mathcal{K}^\perp$, the ellipsoid depends on $\ket{a_0}$ only through $\|\ket{a_0}\|$. The fixed vectors $\boldsymbol{v}_0$ and $\boldsymbol{v}_\mathrm{tar}$ depend on $\ket{\psi}$ and on the reference dilation, not on $\ket{a_0}$. Hence $p_{\max}$ is a function of $\|\ket{a_0}\|$ alone.

Orthogonally decompose $\boldsymbol{v}_0=\beta\hat{\boldsymbol{v}}_\mathrm{tar}+\boldsymbol{v}_0^\perp$ and $\boldsymbol{w}=w^\parallel\hat{\boldsymbol{v}}_\mathrm{tar}+\boldsymbol{w}^\perp$, with $\hat{\boldsymbol{v}}_\mathrm{tar}=\boldsymbol{v}_\mathrm{tar}/\|\boldsymbol{v}_\mathrm{tar}\|$ a unit vector. The calibration condition~\eqref{eq:vec} requires $\boldsymbol{w}^\perp=-\boldsymbol{v}_0^\perp$ and $w^\parallel=|\alpha|\|\boldsymbol{v}_\mathrm{tar}\|-\beta$, so calibration is possible only if the ellipsoid contains a point with this orthogonal component; when it does, the largest amplitude corresponds to the largest parallel component, as illustrated in Fig.~\ref{Figure2}. Substituting $\boldsymbol{w} = \alpha\boldsymbol{v}_\mathrm{tar} - \boldsymbol{v}_0$ into $\boldsymbol{w}^\dagger\boldsymbol{M}\boldsymbol{w} = \|\ket{\chi^\perp}\|^2$ gives a quadratic equation for the amplitude $r := |\alpha|\|\boldsymbol{v}_\mathrm{tar}\|$, 
\begin{equation}
  Ar^2-2r\Re \left(\mathrm{e}^{\mathrm{i}\varphi}B\right)+C_0=\|\ket{\chi^\perp}\|^2,
  \label{eq:quadratic}
\end{equation}
where we set $\alpha=|\alpha|\mathrm{e}^{\mathrm{i}\varphi}$, $A=\expct{\hat{\boldsymbol{v}}_\mathrm{tar}}{\boldsymbol{M}}{\hat{\boldsymbol{v}}_\mathrm{tar}}$, $B=\expct{\hat{\boldsymbol{v}}_\mathrm{tar}}{\boldsymbol{M}}{\boldsymbol{v}_0}$, and $C_0=\expct{\boldsymbol{v}_0}{\boldsymbol{M}}{\boldsymbol{v}_0}$. Choosing $\varphi=-\arg B$ maximizes the second term, and the larger root is
\begin{equation}
  r_{\max}=\frac{|B|+\sqrt{|B|^2-A\bigl(C_0-\|\ket{\chi^\perp}\|^2\bigr)}}{A}.
\label{eq:rmax}
\end{equation}
The larger root yields the maximal success amplitude
\begin{equation}
  |\alpha_{\max}| =\frac{r_{\max}}{\|\boldsymbol{v}_\mathrm{tar}\|}= \frac{\bigl|\expct{\hat{\boldsymbol{v}}_\mathrm{tar}}{\boldsymbol{M}}{\boldsymbol{v}_0}\bigr| + \sqrt{\mathcal{D}}}
  {\expct{\hat{\boldsymbol{v}}_\mathrm{tar}}{\boldsymbol{M}}{\hat{\boldsymbol{v}}_\mathrm{tar}} \|\boldsymbol{v}_\mathrm{tar}\|},
\label{eq:alphamax}
\end{equation}
with $\mathcal{D} = \bigl|\expct{\hat{\boldsymbol{v}}_\mathrm{tar}}{\boldsymbol{M}}{\boldsymbol{v}_0}\bigr|^2 - \expct{\hat{\boldsymbol{v}}_\mathrm{tar}}{\boldsymbol{M}}{\hat{\boldsymbol{v}}_\mathrm{tar}}(\expct{\boldsymbol{v}_0}{\boldsymbol{M}}{\boldsymbol{v}_0} - \|\ket{\chi^\perp}\|^2)$. The discriminant $\mathcal{D}$ is non-negative when the orthogonal component of $\boldsymbol{v}_0$ is compatible with the ellipsoid, i.e., when a calibrated implementation exists. The maximal success probability is 
\begin{equation}
    p_{\max} = |\alpha_{\max}|^2\frac{\|\boldsymbol{v}_\mathrm{tar}\|^2}{\|\ket{\chi}\|^2}.
\label{eq:pmax}
\end{equation}
Attainability of $p_{\max}$ is discussed in Appendix~\ref{sec:Attain}

The normalized post-selected state is related to the Hermitian evolution via $S^{-1}$: $\ket{\psi_\mathrm{sel}} \propto S^{-1}\ket{\phi(t)}$, where $\ket{\phi(t)} = \mathrm{e}^{-\mathrm{i}ht} S\ket{\psi}/\|S\ket{\psi}\|$ is normalized. Since $S=\eta^{1/2}$ is fixed by $H(\theta)$ through its biorthogonal eigenvectors, the map $S^{-1}$ depends on $\theta$. Let $\mathcal{F}_\mathrm{H}$ be the QFI of $\ket{\phi(t)}$. For an invertible transformation $A(\theta)$, the derivative of $A\ket{\phi}$ is generated by the covariant derivative $D_\theta=\partial_\theta+A^{-1}\partial_\theta A$, and the QFI of $A\ket{\phi}/\|A\ket{\phi}\|$ \cite{Braunstein94May} is given by (see Appendix.~\ref{sec:TransQFI} for derivation)
\begin{equation}
  \mathcal{F}_{A} = 4\frac{\expct{D_\theta\phi}{A^\dagger A}{D_\theta\phi}
                            \expct{\phi}{A^\dagger A}{\phi}
                          - \bigl|\expct{D_\theta\phi}{A^\dagger A}{\phi}\bigr|^2}
                          {\expct{\phi}{A^\dagger A}{\phi}^2}.
\end{equation}
Setting $A=S^{-1}$ gives $A^\dagger A = \eta^{-1}$ and $A^{-1}\partial_\theta A=-\dot{S}S^{-1}$, so $D_\theta=\partial_\theta-\dot{S}S^{-1}$. We have $\mathcal{F}_\mathrm{sel} = \kappa\mathcal{F}_\mathrm{H}$ with
\begin{equation}
  \kappa = \frac{\expct{D_\theta\phi}{\eta^{-1}}{D_\theta\phi}
                 \expct{\phi}{\eta^{-1}}{\phi}
               - \bigl|\expct{D_\theta\phi}{\eta^{-1}}{\phi}\bigr|^2}
              {\bigl(\innerprod{\partial_\theta\phi}{\partial_\theta\phi}
                    - |\innerprod{\phi}{\partial_\theta\phi}|^2\bigr)
               \expct{\phi}{\eta^{-1}}{\phi}^2},
  \label{eq:kappa}
\end{equation}
which quantifies the metric-induced deformation of the state space and its motion along the estimation path \footnote{Eq.~\eqref{eq:kappa} presupposes $\mathcal{F}_\mathrm{H}>0$. If $\mathcal{F}_\mathrm{H}$ vanishes, $\kappa$ diverges while the product $\kappa\mathcal{F}_\mathrm{H}=\mathcal{F}_\mathrm{sel}$ stays finite, and the bound is read through this product.}. 

Combining $\mathcal{F}_\mathrm{sel} = \kappa\mathcal{F}_\mathrm{H}$ with the maximal success probability yields the following theorem:

\begin{theorem}[Tight conditional upper bound]
\label{thm:conditional}
Within the class $\mathcal{C}$, under the calibration condition, the conditional Fisher information satisfies
\begin{equation}
\mathcal{F}_\mathrm{cond} \le p_{\max}\kappa \mathcal{F}_\mathrm{H},
\label{eq:bound}
\end{equation}
where $p_{\max}$ is given by Eq.~\eqref{eq:pmax} and $\kappa$ by Eq.~\eqref{eq:kappa}. Equality is achievable by an explicit implementation in $\mathcal{C}$.
\end{theorem}

Theorem~\ref{thm:conditional} separates the precision loss into two independent factors: the maximum fraction $p_{\max}$ of trials surviving post-selection under optimal alignment within $\mathcal{C}$, and the intrinsic metric factor $\kappa$ fixed by $H$ (note that $\eta$ is determined by $H$). Factor $p_{\max}\kappa$ thus converts the Hermitian QFI into the conditional CFI. In practical sensor design, one seeks to increase $p_{\max}$ by optimizing the mode weight $\|\ket{a_0}\|$ and the unitary $\tilde{\mathcal{U}}$, while $\kappa$ is fixed by the non-Hermitian structure and the operating point and cannot be changed within $\mathcal{C}$. 

When both branches are recorded, the total CFI is $\mathcal{F}=\mathcal{F}_0+\mathcal{F}_1$, with $\mathcal{F}_1$ decomposed in Eq.~\eqref{eq:split}. The term $p_\mathrm{fail}\sum_x \dot{\lambda}_x^2/\lambda_x$ is the CFI that the shape of the discarded distribution carries about $\theta$. A measurement cannot extract more than the QFI of the state it is performed on, so
\begin{equation}
\frac{(\dot{p}_\mathrm{fail})^2}{p_\mathrm{fail}} \le \mathcal{F}_1 \le \frac{(\dot{p}_\mathrm{fail})^2}{p_\mathrm{fail}} + p_\mathrm{fail}\mathcal{Q}(\ket{\phi_1}),
\label{eq:sandwich}
\end{equation}
where $\mathcal{Q}(\ket{\phi_1})$ is the QFI of the normalized discarded state $\ket{\phi_1}$.

\section{Conclusion}
\label{sec:Conclusion}

We have shown that a pseudo-Hermitian qubit sensor is not characterized by its Hamiltonian alone but by the family of calibrated implementations, and have established tight lower and upper bounds on the achievable Fisher information. The lower bound quantifies the information floor set by the parameter-dependent success probability, and the upper bound separates the optimizable part of the precision from the part fixed by the metric. Natural extensions include lifting the bounds to qudit sensors where the family of implementations enlarges \cite{Shi25PRA, McDonald20NC}, multi-parameter estimation with CFI-matrix trade-offs \cite{Liu20JPA}, and incorporating realistic noise models \cite{Wiersig26RepProgPhys, Yang26arXiv} to close the gap between these bounds and the precision reported in experiments.

\begin{acknowledgments}
\textit{Acknowledgments---}L.L. acknowledges support from the Fundamental and Interdisciplinary Disciplines Breakthrough Plan of the Ministry of Education of China (grant No. JYB2025XDXM115), the Ministry of Education of China Scientific Research Innovation Capability Support Project for Young Faculty (grant No. SRICSPYF-ZY2025009), the Tsinghua University Initiative Scientific Research Program, the National Key Research and Development Program of China (grant No. 2020YFA0715000), and the National Natural Science Foundation of China (grant No. 62075111); K.-M.X. acknowledges support from the Fundamental and Interdisciplinary Disciplines Breakthrough Plan of the Ministry of Education of China (grant Nos. JYB2025XDXM115 and JYB2025XDXM201) and the Beijing Science and Technology Planning Project (grant No. Z25110100040000); H.-B.S. acknowledges support from the National Natural Science Foundation of China (grant No. 61960206003) and Tsinghua-Foshan Innovation Special Fund (grant No. 2021THFS0102).
\end{acknowledgments}

\vspace{0.5em}

\section*{Data availability}

No data were created or analyzed in this study.

\begin{appendix}

\section{Attainability of maximum success probability}
\label{sec:Attain}

Equation~\eqref{eq:rmax} is attained within $\mathcal{C}$. Let $\mathcal{X}\mathcal{U}_0\mathcal{X}=\mathcal{V}_1C\mathcal{W}_1^\dagger$ be the singular value decomposition fixed by the dynamics, choose $\mathcal{W}_1=\mathbb{I}$ and $\mathcal{V}_1=(\mathcal{X}\mathcal{U}_0\mathcal{X})C^{-1}$, and let $\mathcal{W}_2$ be any unitary with $\mathcal{W}_2^\dagger\ket{\chi^\perp}=\Sigma^{-1}\mathcal{V}_1^\dagger\boldsymbol{w}$. Such a unitary exists because both vectors have the same norm, $\|\Sigma^{-1}\mathcal{V}_1^\dagger\boldsymbol{w}\|^2=\boldsymbol{w}^\dagger\boldsymbol{M}\boldsymbol{w}=\|\ket{\chi^\perp}\|^2$ by Eq.~\eqref{eq:ellipsoid}. The element of $\mathcal{C}$ obtained from Eq.~\eqref{eq:CS2} then reproduces the chosen $\boldsymbol{w}$, and $\mathcal{V}_2=\mathbb{I}$ may be used since it does not enter $\boldsymbol{w}$.

By Lemma~\ref{lem:norm}, $p_{\max}$ depends on $\ket{a_0}$ only through $\|\ket{a_0}\|$. We write $u=\|\ket{a_0}\|^2$ and $\mathcal{N}=\|\ket{\chi}\|^2=\|\ket{\psi}\|^2+u$. Three features follow from Eq.~\eqref{eq:rmax}.
First, if $\boldsymbol{v}_0$ is not parallel to $\boldsymbol{v}_\mathrm{tar}$, calibration is impossible for small $u$: the ellipsoid shrinks to a point as $u\to0$, so $\boldsymbol{w}^\perp=-\boldsymbol{v}_0^\perp$ cannot be satisfied. There is therefore a threshold $u_{\min}>0$. Second, differentiating Eq.~\eqref{eq:quadratic} at fixed phase gives $\mathrm{d}r/\mathrm{d}u=1/[2(rA-|B|)]$ and hence
\begin{equation}
  \frac{\mathrm{d}p_{\max}}{\mathrm{d}u}
  =\frac{1}{\mathcal{N}^2}\left[\frac{r\,\mathcal{N}}{rA-|B|}-r^2\right],
  \label{eq:slope}
\end{equation}
which diverges to $+\infty$ as $u\to u_{\min}^+$, because $rA-|B|\to0^+$ there. Third, for large $u$ one has $r\simeq\sqrt{u/A}+|B|/A$ and
\begin{equation}
  p_{\max}=\frac{1}{A}+\frac{2|B|\sqrt{u/A}-\|\psi\|^2}{A\,\mathcal{N}}+\mathcal{O}(u^{-3/2}),
  \label{eq:asympt}
\end{equation}
so $p_{\max}$ decreases towards $1/A$ from above. For $s_i>0$ one has $A\ge1$, so the asymptote does not exceed unity. The success probability therefore increases steeply away from the threshold and decreases at large $u$: it has an interior maximum in $\|\ket{a_0}\|$.

\section{Transformation of QFI under a Linear Map}
\label{sec:TransQFI}

We derive the QFI of a pure state acted upon by an invertible linear map that may itself depend on the parameter, and specialize the result to the metric transform that relates the post-selected state to the Hermitian evolution.

Let $\ket{\phi(\theta)}$ be a normalized pure state, $A(\theta)$ an invertible linear map, and $\dot{A}\equiv\partial_\theta A$. The normalized transformed state and its squared norm read
\begin{equation}
  \ket{\psi_A}=\frac{A\ket{\phi}}{\sqrt{N}},\qquad
  N(\theta)=\expct{\phi}{A^\dagger A}{\phi}.
  \label{eq:psiA}
\end{equation}
Because $A$ may depend on $\theta$, the derivative of $A\ket{\phi}$ is generated by the covariant derivative
\begin{equation}
  D_\theta\equiv\partial_\theta+A^{-1}\dot{A},\qquad
  \partial_\theta\bigl(A\ket{\phi}\bigr)=A\,D_\theta\ket{\phi},
  \label{eq:Dtheta}
\end{equation}
With $\ket{\psi_A'}:=\partial_\theta\ket{\psi_A}$, Eq.~\eqref{eq:psiA} gives
\begin{equation}
  \ket{\psi_A'}=\frac{A\,D_\theta\ket{\phi}}{\sqrt{N}}
  -\frac{\dot{N}}{2N^{3/2}}A\ket{\phi}.
  \label{eq:psiAder}
\end{equation}
With $M\equiv A^\dagger A$ the derivative of the norm is $\dot{N}=\expct{\phi}{\dot{M}}{\phi}+2\Re\expct{D_\theta\phi}{M}{\phi}$, and the two inner products entering the pure-state QFI become
\begin{align}
  \innerprod{\psi_A}{\psi_A'}
  &=\frac{\expct{\phi}{M}{D_\theta\phi}}{N}-\frac{\dot{N}}{2N}
   =\frac{\mathrm{i}\,\Im\expct{\phi}{M}{D_\theta\phi}}{N},
  \label{eq:ov1}\\[2pt]
  \innerprod{\psi_A'}{\psi_A'}
  &=\frac{\expct{D_\theta\phi}{M}{D_\theta\phi}}{N}-\frac{\dot{N}^2}{4N^2},
  \label{eq:ov2}
\end{align}
where the second equality of Eq.~\eqref{eq:ov1} uses $\dot{N}=2\Re\expct{\phi}{M}{D_\theta\phi}$. Inserting Eqs.~\eqref{eq:ov1} and \eqref{eq:ov2} into the QFI formula of pure states \cite{Pezze18RMP} $\mathcal{F}_A=4(\innerprod{\psi_A'}{\psi_A'}-|\innerprod{\psi_A}{\psi_A'}|^2)$, every term containing $\dot{N}$ cancels and we obtain
\begin{equation}
  \mathcal{F}_A=4\,\frac{\expct{D_\theta\phi}{A^\dagger A}{D_\theta\phi}\,
  \expct{\phi}{A^\dagger A}{\phi}
  -\bigl|\expct{D_\theta\phi}{A^\dagger A}{\phi}\bigr|^2}
  {\bigl(\expct{\phi}{A^\dagger A}{\phi}\bigr)^2}.
  \label{eq:FA}
\end{equation}
Equation~\eqref{eq:FA} is the QFI of a state transformed by an invertible map $A(\theta)$.

\end{appendix}


\begin{thebibliography}{45}%
\makeatletter
\providecommand \@ifxundefined [1]{%
 \@ifx{#1\undefined}
}%
\providecommand \@ifnum [1]{%
 \ifnum #1\expandafter \@firstoftwo
 \else \expandafter \@secondoftwo
 \fi
}%
\providecommand \@ifx [1]{%
 \ifx #1\expandafter \@firstoftwo
 \else \expandafter \@secondoftwo
 \fi
}%
\providecommand \natexlab [1]{#1}%
\providecommand \enquote  [1]{``#1''}%
\providecommand \bibnamefont  [1]{#1}%
\providecommand \bibfnamefont [1]{#1}%
\providecommand \citenamefont [1]{#1}%
\providecommand \href@noop [0]{\@secondoftwo}%
\providecommand \href [0]{\begingroup \@sanitize@url \@href}%
\providecommand \@href[1]{\@@startlink{#1}\@@href}%
\providecommand \@@href[1]{\endgroup#1\@@endlink}%
\providecommand \@sanitize@url [0]{\catcode `\\12\catcode `\$12\catcode
  `\&12\catcode `\#12\catcode `\^12\catcode `\_12\catcode `\%12\relax}%
\providecommand \@@startlink[1]{}%
\providecommand \@@endlink[0]{}%
\providecommand \url  [0]{\begingroup\@sanitize@url \@url }%
\providecommand \@url [1]{\endgroup\@href {#1}{\urlprefix }}%
\providecommand \urlprefix  [0]{URL }%
\providecommand \Eprint [0]{\href }%
\providecommand \doibase [0]{https://doi.org/}%
\providecommand \selectlanguage [0]{\@gobble}%
\providecommand \bibinfo  [0]{\@secondoftwo}%
\providecommand \bibfield  [0]{\@secondoftwo}%
\providecommand \translation [1]{[#1]}%
\providecommand \BibitemOpen [0]{}%
\providecommand \bibitemStop [0]{}%
\providecommand \bibitemNoStop [0]{.\EOS\space}%
\providecommand \EOS [0]{\spacefactor3000\relax}%
\providecommand \BibitemShut  [1]{\csname bibitem#1\endcsname}%
\let\auto@bib@innerbib\@empty
\bibitem [{\citenamefont {Bender}\ and\ \citenamefont
  {Boettcher}(1998)}]{Bender98Jul}%
  \BibitemOpen
  \bibfield  {author} {\bibinfo {author} {\bibfnamefont {C.~M.}\ \bibnamefont
  {Bender}}\ and\ \bibinfo {author} {\bibfnamefont {S.}~\bibnamefont
  {Boettcher}},\ }\bibfield  {title} {\bibinfo {title} {Real spectra in
  non-{Hermitian Hamiltonians} having $\mathcal{P}\mathcal{T}$ symmetry},\
  }\href {https://doi.org/10.1103/PhysRevLett.80.5243} {\bibfield  {journal}
  {\bibinfo  {journal} {Phys. Rev. Lett.}\ }\textbf {\bibinfo {volume} {80}},\
  \bibinfo {pages} {5243} (\bibinfo {year} {1998})}\BibitemShut {NoStop}%
\bibitem [{\citenamefont {Bergholtz}\ \emph {et~al.}(2021)\citenamefont
  {Bergholtz}, \citenamefont {Budich},\ and\ \citenamefont
  {Kunst}}]{Bergholtz21RMP}%
  \BibitemOpen
  \bibfield  {author} {\bibinfo {author} {\bibfnamefont {E.~J.}\ \bibnamefont
  {Bergholtz}}, \bibinfo {author} {\bibfnamefont {J.~C.}\ \bibnamefont
  {Budich}},\ and\ \bibinfo {author} {\bibfnamefont {F.~K.}\ \bibnamefont
  {Kunst}},\ }\bibfield  {title} {\bibinfo {title} {Exceptional topology of
  non-hermitian systems},\ }\href
  {https://doi.org/10.1103/RevModPhys.93.015005} {\bibfield  {journal}
  {\bibinfo  {journal} {Rev. Mod. Phys.}\ }\textbf {\bibinfo {volume} {93}},\
  \bibinfo {pages} {015005} (\bibinfo {year} {2021})}\BibitemShut {NoStop}%
\bibitem [{\citenamefont {Bender}\ and\ \citenamefont
  {Hook}(2024)}]{Bender24RMP}%
  \BibitemOpen
  \bibfield  {author} {\bibinfo {author} {\bibfnamefont {C.~M.}\ \bibnamefont
  {Bender}}\ and\ \bibinfo {author} {\bibfnamefont {D.~W.}\ \bibnamefont
  {Hook}},\ }\bibfield  {title} {\bibinfo {title} {$\mathcal{PT}$-symmetric
  quantum mechanics},\ }\href {https://doi.org/10.1103/RevModPhys.96.045002}
  {\bibfield  {journal} {\bibinfo  {journal} {Rev. Mod. Phys.}\ }\textbf
  {\bibinfo {volume} {96}},\ \bibinfo {pages} {045002} (\bibinfo {year}
  {2024})}\BibitemShut {NoStop}%
\bibitem [{\citenamefont {Li}\ \emph {et~al.}(2023)\citenamefont {Li},
  \citenamefont {Wei}, \citenamefont {Cotrufo}, \citenamefont {Chen},
  \citenamefont {Mann}, \citenamefont {Ni}, \citenamefont {Xu}, \citenamefont
  {Chen}, \citenamefont {Wang}, \citenamefont {Fan}, \citenamefont {Qiu},
  \citenamefont {Al{\`u}},\ and\ \citenamefont {Chen}}]{Li23NN}%
  \BibitemOpen
  \bibfield  {author} {\bibinfo {author} {\bibfnamefont {A.}~\bibnamefont
  {Li}}, \bibinfo {author} {\bibfnamefont {H.}~\bibnamefont {Wei}}, \bibinfo
  {author} {\bibfnamefont {M.}~\bibnamefont {Cotrufo}}, \bibinfo {author}
  {\bibfnamefont {W.}~\bibnamefont {Chen}}, \bibinfo {author} {\bibfnamefont
  {S.}~\bibnamefont {Mann}}, \bibinfo {author} {\bibfnamefont {X.}~\bibnamefont
  {Ni}}, \bibinfo {author} {\bibfnamefont {B.}~\bibnamefont {Xu}}, \bibinfo
  {author} {\bibfnamefont {J.}~\bibnamefont {Chen}}, \bibinfo {author}
  {\bibfnamefont {J.}~\bibnamefont {Wang}}, \bibinfo {author} {\bibfnamefont
  {S.}~\bibnamefont {Fan}}, \bibinfo {author} {\bibfnamefont {C.-W.}\
  \bibnamefont {Qiu}}, \bibinfo {author} {\bibfnamefont {A.}~\bibnamefont
  {Al{\`u}}},\ and\ \bibinfo {author} {\bibfnamefont {L.}~\bibnamefont
  {Chen}},\ }\bibfield  {title} {\bibinfo {title} {Exceptional points and
  non-{Hermitian} photonics at the nanoscale},\ }\href
  {https://doi.org/10.1038/s41565-023-01408-0} {\bibfield  {journal} {\bibinfo
  {journal} {Nat. Nanotechnol.}\ }\textbf {\bibinfo {volume} {18}},\ \bibinfo
  {pages} {706} (\bibinfo {year} {2023})}\BibitemShut {NoStop}%
\bibitem [{\citenamefont {Wiersig}(2014)}]{Wiersig14May}%
  \BibitemOpen
  \bibfield  {author} {\bibinfo {author} {\bibfnamefont {J.}~\bibnamefont
  {Wiersig}},\ }\bibfield  {title} {\bibinfo {title} {Enhancing the sensitivity
  of frequency and energy splitting detection by using exceptional points:
  Application to microcavity sensors for single-particle detection},\ }\href
  {https://doi.org/10.1103/PhysRevLett.112.203901} {\bibfield  {journal}
  {\bibinfo  {journal} {Phys. Rev. Lett.}\ }\textbf {\bibinfo {volume} {112}},\
  \bibinfo {pages} {203901} (\bibinfo {year} {2014})}\BibitemShut {NoStop}%
\bibitem [{\citenamefont {Wiersig}(2016)}]{Wiersig16PRA}%
  \BibitemOpen
  \bibfield  {author} {\bibinfo {author} {\bibfnamefont {J.}~\bibnamefont
  {Wiersig}},\ }\bibfield  {title} {\bibinfo {title} {Sensors operating at
  exceptional points: General theory},\ }\href
  {https://doi.org/10.1103/PhysRevA.93.033809} {\bibfield  {journal} {\bibinfo
  {journal} {Phys. Rev. A}\ }\textbf {\bibinfo {volume} {93}},\ \bibinfo
  {pages} {033809} (\bibinfo {year} {2016})}\BibitemShut {NoStop}%
\bibitem [{\citenamefont {Mostafazadeh}(2002)}]{Mostafazadeh02JMathPhys}%
  \BibitemOpen
  \bibfield  {author} {\bibinfo {author} {\bibfnamefont {A.}~\bibnamefont
  {Mostafazadeh}},\ }\bibfield  {title} {\bibinfo {title} {Pseudo-{Hermiticity}
  versus {PT} symmetry: The necessary condition for the reality of the spectrum
  of a non-{Hermitian Hamiltonian}},\ }\href
  {https://doi.org/10.1063/1.1418246} {\bibfield  {journal} {\bibinfo
  {journal} {J. Math. Phys.}\ }\textbf {\bibinfo {volume} {43}},\ \bibinfo
  {pages} {205} (\bibinfo {year} {2002})}\BibitemShut {NoStop}%
\bibitem [{\citenamefont {Chen}\ \emph {et~al.}(2017)\citenamefont {Chen},
  \citenamefont {Kaya~{\"O}zdemir}, \citenamefont {Zhao}, \citenamefont
  {Wiersig},\ and\ \citenamefont {Yang}}]{Chen17N}%
  \BibitemOpen
  \bibfield  {author} {\bibinfo {author} {\bibfnamefont {W.}~\bibnamefont
  {Chen}}, \bibinfo {author} {\bibfnamefont {{\c{S}}.}~\bibnamefont
  {Kaya~{\"O}zdemir}}, \bibinfo {author} {\bibfnamefont {G.}~\bibnamefont
  {Zhao}}, \bibinfo {author} {\bibfnamefont {J.}~\bibnamefont {Wiersig}},\ and\
  \bibinfo {author} {\bibfnamefont {L.}~\bibnamefont {Yang}},\ }\bibfield
  {title} {\bibinfo {title} {Exceptional points enhance sensing in an optical
  microcavity},\ }\href {https://doi.org/10.1038/nature23281} {\bibfield
  {journal} {\bibinfo  {journal} {Nature}\ }\textbf {\bibinfo {volume} {548}},\
  \bibinfo {pages} {192} (\bibinfo {year} {2017})}\BibitemShut {NoStop}%
\bibitem [{\citenamefont {Hodaei}\ \emph {et~al.}(2017)\citenamefont {Hodaei},
  \citenamefont {Hassan}, \citenamefont {Wittek}, \citenamefont
  {Garcia-Gracia}, \citenamefont {El-Ganainy}, \citenamefont
  {Christodoulides},\ and\ \citenamefont {Khajavikhan}}]{Hodaei17N}%
  \BibitemOpen
  \bibfield  {author} {\bibinfo {author} {\bibfnamefont {H.}~\bibnamefont
  {Hodaei}}, \bibinfo {author} {\bibfnamefont {A.~U.}\ \bibnamefont {Hassan}},
  \bibinfo {author} {\bibfnamefont {S.}~\bibnamefont {Wittek}}, \bibinfo
  {author} {\bibfnamefont {H.}~\bibnamefont {Garcia-Gracia}}, \bibinfo {author}
  {\bibfnamefont {R.}~\bibnamefont {El-Ganainy}}, \bibinfo {author}
  {\bibfnamefont {D.~N.}\ \bibnamefont {Christodoulides}},\ and\ \bibinfo
  {author} {\bibfnamefont {M.}~\bibnamefont {Khajavikhan}},\ }\bibfield
  {title} {\bibinfo {title} {Enhanced sensitivity at higher-order exceptional
  points},\ }\href {https://doi.org/10.1038/nature23280} {\bibfield  {journal}
  {\bibinfo  {journal} {Nature}\ }\textbf {\bibinfo {volume} {548}},\ \bibinfo
  {pages} {187} (\bibinfo {year} {2017})}\BibitemShut {NoStop}%
\bibitem [{\citenamefont {Mortensen}\ \emph {et~al.}(2018)\citenamefont
  {Mortensen}, \citenamefont {Gon\c{c}alves}, \citenamefont {Khajavikhan},
  \citenamefont {Christodoulides}, \citenamefont {Tserkezis},\ and\
  \citenamefont {Wolff}}]{Mortensen18Optica}%
  \BibitemOpen
  \bibfield  {author} {\bibinfo {author} {\bibfnamefont {N.~A.}\ \bibnamefont
  {Mortensen}}, \bibinfo {author} {\bibfnamefont {P.~A.~D.}\ \bibnamefont
  {Gon\c{c}alves}}, \bibinfo {author} {\bibfnamefont {M.}~\bibnamefont
  {Khajavikhan}}, \bibinfo {author} {\bibfnamefont {D.~N.}\ \bibnamefont
  {Christodoulides}}, \bibinfo {author} {\bibfnamefont {C.}~\bibnamefont
  {Tserkezis}},\ and\ \bibinfo {author} {\bibfnamefont {C.}~\bibnamefont
  {Wolff}},\ }\bibfield  {title} {\bibinfo {title} {Fluctuations and
  noise-limited sensing near the exceptional point of parity-time-symmetric
  resonator systems},\ }\href {https://doi.org/10.1364/OPTICA.5.001342}
  {\bibfield  {journal} {\bibinfo  {journal} {Optica}\ }\textbf {\bibinfo
  {volume} {5}},\ \bibinfo {pages} {1342} (\bibinfo {year} {2018})}\BibitemShut
  {NoStop}%
\bibitem [{\citenamefont {Duggan}\ \emph {et~al.}(2022)\citenamefont {Duggan},
  \citenamefont {Mann},\ and\ \citenamefont {Al{\`u}}}]{Duggan22ACSPhotonics}%
  \BibitemOpen
  \bibfield  {author} {\bibinfo {author} {\bibfnamefont {R.}~\bibnamefont
  {Duggan}}, \bibinfo {author} {\bibfnamefont {S.~A.}\ \bibnamefont {Mann}},\
  and\ \bibinfo {author} {\bibfnamefont {A.}~\bibnamefont {Al{\`u}}},\
  }\bibfield  {title} {\bibinfo {title} {Limitations of sensing at an
  exceptional point},\ }\href {https://doi.org/10.1021/acsphotonics.1c01535}
  {\bibfield  {journal} {\bibinfo  {journal} {ACS Photonics}\ }\textbf
  {\bibinfo {volume} {9}},\ \bibinfo {pages} {1554} (\bibinfo {year}
  {2022})}\BibitemShut {NoStop}%
\bibitem [{\citenamefont {Wang}\ \emph {et~al.}(2020)\citenamefont {Wang},
  \citenamefont {Lai}, \citenamefont {Yuan}, \citenamefont {Suh},\ and\
  \citenamefont {Vahala}}]{Wang20NC}%
  \BibitemOpen
  \bibfield  {author} {\bibinfo {author} {\bibfnamefont {H.}~\bibnamefont
  {Wang}}, \bibinfo {author} {\bibfnamefont {Y.-H.}\ \bibnamefont {Lai}},
  \bibinfo {author} {\bibfnamefont {Z.}~\bibnamefont {Yuan}}, \bibinfo {author}
  {\bibfnamefont {M.-G.}\ \bibnamefont {Suh}},\ and\ \bibinfo {author}
  {\bibfnamefont {K.}~\bibnamefont {Vahala}},\ }\bibfield  {title} {\bibinfo
  {title} {Petermann-factor sensitivity limit near an exceptional point in a
  {Brillouin} ring laser gyroscope},\ }\href
  {https://doi.org/10.1038/s41467-020-15341-6} {\bibfield  {journal} {\bibinfo
  {journal} {Nat. Commun.}\ }\textbf {\bibinfo {volume} {11}},\ \bibinfo
  {pages} {1610} (\bibinfo {year} {2020})}\BibitemShut {NoStop}%
\bibitem [{\citenamefont {Combes}\ \emph {et~al.}(2014)\citenamefont {Combes},
  \citenamefont {Ferrie}, \citenamefont {Jiang},\ and\ \citenamefont
  {Caves}}]{Combes14PRA}%
  \BibitemOpen
  \bibfield  {author} {\bibinfo {author} {\bibfnamefont {J.}~\bibnamefont
  {Combes}}, \bibinfo {author} {\bibfnamefont {C.}~\bibnamefont {Ferrie}},
  \bibinfo {author} {\bibfnamefont {Z.}~\bibnamefont {Jiang}},\ and\ \bibinfo
  {author} {\bibfnamefont {C.~M.}\ \bibnamefont {Caves}},\ }\bibfield  {title}
  {\bibinfo {title} {Quantum limits on postselected, probabilistic quantum
  metrology},\ }\href {https://doi.org/10.1103/PhysRevA.89.052117} {\bibfield
  {journal} {\bibinfo  {journal} {Phys. Rev. A}\ }\textbf {\bibinfo {volume}
  {89}},\ \bibinfo {pages} {052117} (\bibinfo {year} {2014})}\BibitemShut
  {NoStop}%
\bibitem [{\citenamefont {Zeng}\ \emph {et~al.}(2025)\citenamefont {Zeng},
  \citenamefont {Liu}, \citenamefont {Xia}, \citenamefont {Zhang},\ and\
  \citenamefont {Nori}}]{Zeng25PRR}%
  \BibitemOpen
  \bibfield  {author} {\bibinfo {author} {\bibfnamefont {N.}~\bibnamefont
  {Zeng}}, \bibinfo {author} {\bibfnamefont {T.}~\bibnamefont {Liu}}, \bibinfo
  {author} {\bibfnamefont {K.}~\bibnamefont {Xia}}, \bibinfo {author}
  {\bibfnamefont {Y.-R.}\ \bibnamefont {Zhang}},\ and\ \bibinfo {author}
  {\bibfnamefont {F.}~\bibnamefont {Nori}},\ }\bibfield  {title} {\bibinfo
  {title} {Non-{Hermitian} sensing from the perspective of postselected
  measurements},\ }\href {https://doi.org/10.1103/g3n3-gh49} {\bibfield
  {journal} {\bibinfo  {journal} {Phys. Rev. Res.}\ }\textbf {\bibinfo {volume}
  {7}},\ \bibinfo {pages} {043219} (\bibinfo {year} {2025})}\BibitemShut
  {NoStop}%
\bibitem [{\citenamefont {Langbein}(2018)}]{Langbein18PRA}%
  \BibitemOpen
  \bibfield  {author} {\bibinfo {author} {\bibfnamefont {W.}~\bibnamefont
  {Langbein}},\ }\bibfield  {title} {\bibinfo {title} {No exceptional precision
  of exceptional-point sensors},\ }\href
  {https://doi.org/10.1103/PhysRevA.98.023805} {\bibfield  {journal} {\bibinfo
  {journal} {Phys. Rev. A}\ }\textbf {\bibinfo {volume} {98}},\ \bibinfo
  {pages} {023805} (\bibinfo {year} {2018})}\BibitemShut {NoStop}%
\bibitem [{\citenamefont {Chen}\ \emph {et~al.}(2019)\citenamefont {Chen},
  \citenamefont {Jin},\ and\ \citenamefont {Liu}}]{Chen19NJP}%
  \BibitemOpen
  \bibfield  {author} {\bibinfo {author} {\bibfnamefont {C.}~\bibnamefont
  {Chen}}, \bibinfo {author} {\bibfnamefont {L.}~\bibnamefont {Jin}},\ and\
  \bibinfo {author} {\bibfnamefont {R.-B.}\ \bibnamefont {Liu}},\ }\bibfield
  {title} {\bibinfo {title} {Sensitivity of parameter estimation near the
  exceptional point of a non-{Hermitian} system},\ }\href
  {https://doi.org/10.1088/1367-2630/ab32ab} {\bibfield  {journal} {\bibinfo
  {journal} {New J. Phys.}\ }\textbf {\bibinfo {volume} {21}},\ \bibinfo
  {pages} {083002} (\bibinfo {year} {2019})}\BibitemShut {NoStop}%
\bibitem [{\citenamefont {Lau}\ and\ \citenamefont {Clerk}(2018)}]{Lau18NC}%
  \BibitemOpen
  \bibfield  {author} {\bibinfo {author} {\bibfnamefont {H.-K.}\ \bibnamefont
  {Lau}}\ and\ \bibinfo {author} {\bibfnamefont {A.~A.}\ \bibnamefont
  {Clerk}},\ }\bibfield  {title} {\bibinfo {title} {Fundamental limits and
  non-reciprocal approaches in non-{Hermitian} quantum sensing},\ }\href
  {https://doi.org/10.1038/s41467-018-06477-7} {\bibfield  {journal} {\bibinfo
  {journal} {Nat. Commun.}\ }\textbf {\bibinfo {volume} {9}},\ \bibinfo {pages}
  {4320} (\bibinfo {year} {2018})}\BibitemShut {NoStop}%
\bibitem [{\citenamefont {Wu}\ \emph {et~al.}(2019)\citenamefont {Wu},
  \citenamefont {Liu}, \citenamefont {Geng}, \citenamefont {Song},
  \citenamefont {Ye}, \citenamefont {Duan}, \citenamefont {Rong},\ and\
  \citenamefont {Du}}]{Wu19S}%
  \BibitemOpen
  \bibfield  {author} {\bibinfo {author} {\bibfnamefont {Y.}~\bibnamefont
  {Wu}}, \bibinfo {author} {\bibfnamefont {W.}~\bibnamefont {Liu}}, \bibinfo
  {author} {\bibfnamefont {J.}~\bibnamefont {Geng}}, \bibinfo {author}
  {\bibfnamefont {X.}~\bibnamefont {Song}}, \bibinfo {author} {\bibfnamefont
  {X.}~\bibnamefont {Ye}}, \bibinfo {author} {\bibfnamefont {C.-K.}\
  \bibnamefont {Duan}}, \bibinfo {author} {\bibfnamefont {X.}~\bibnamefont
  {Rong}},\ and\ \bibinfo {author} {\bibfnamefont {J.}~\bibnamefont {Du}},\
  }\bibfield  {title} {\bibinfo {title} {Observation of parity-time symmetry
  breaking in a single-spin system},\ }\href
  {https://doi.org/10.1126/science.aaw8205} {\bibfield  {journal} {\bibinfo
  {journal} {Science}\ }\textbf {\bibinfo {volume} {364}},\ \bibinfo {pages}
  {878} (\bibinfo {year} {2019})}\BibitemShut {NoStop}%
\bibitem [{\citenamefont {Tang}\ \emph {et~al.}(2016)\citenamefont {Tang},
  \citenamefont {Wang}, \citenamefont {Yu}, \citenamefont {He}, \citenamefont
  {Xu}, \citenamefont {Liu}, \citenamefont {Chen}, \citenamefont {Sun},
  \citenamefont {Sun}, \citenamefont {Han}, \citenamefont {Li},\ and\
  \citenamefont {Guo}}]{Tang16NPhoton}%
  \BibitemOpen
  \bibfield  {author} {\bibinfo {author} {\bibfnamefont {J.-S.}\ \bibnamefont
  {Tang}}, \bibinfo {author} {\bibfnamefont {Y.-T.}\ \bibnamefont {Wang}},
  \bibinfo {author} {\bibfnamefont {S.}~\bibnamefont {Yu}}, \bibinfo {author}
  {\bibfnamefont {D.-Y.}\ \bibnamefont {He}}, \bibinfo {author} {\bibfnamefont
  {J.-S.}\ \bibnamefont {Xu}}, \bibinfo {author} {\bibfnamefont {B.-H.}\
  \bibnamefont {Liu}}, \bibinfo {author} {\bibfnamefont {G.}~\bibnamefont
  {Chen}}, \bibinfo {author} {\bibfnamefont {Y.-N.}\ \bibnamefont {Sun}},
  \bibinfo {author} {\bibfnamefont {K.}~\bibnamefont {Sun}}, \bibinfo {author}
  {\bibfnamefont {Y.-J.}\ \bibnamefont {Han}}, \bibinfo {author} {\bibfnamefont
  {C.-F.}\ \bibnamefont {Li}},\ and\ \bibinfo {author} {\bibfnamefont {G.-C.}\
  \bibnamefont {Guo}},\ }\bibfield  {title} {\bibinfo {title} {Experimental
  investigation of the no-signalling principle in parity--time symmetric theory
  using an open quantum system},\ }\href
  {https://doi.org/10.1038/nphoton.2016.144} {\bibfield  {journal} {\bibinfo
  {journal} {Nat. Photonics}\ }\textbf {\bibinfo {volume} {10}},\ \bibinfo
  {pages} {642} (\bibinfo {year} {2016})}\BibitemShut {NoStop}%
\bibitem [{\citenamefont {Xiao}\ \emph {et~al.}(2024)\citenamefont {Xiao},
  \citenamefont {Chu}, \citenamefont {Lin}, \citenamefont {Lin}, \citenamefont
  {Yi}, \citenamefont {Cai},\ and\ \citenamefont {Xue}}]{Xiao24Oct}%
  \BibitemOpen
  \bibfield  {author} {\bibinfo {author} {\bibfnamefont {L.}~\bibnamefont
  {Xiao}}, \bibinfo {author} {\bibfnamefont {Y.}~\bibnamefont {Chu}}, \bibinfo
  {author} {\bibfnamefont {Q.}~\bibnamefont {Lin}}, \bibinfo {author}
  {\bibfnamefont {H.}~\bibnamefont {Lin}}, \bibinfo {author} {\bibfnamefont
  {W.}~\bibnamefont {Yi}}, \bibinfo {author} {\bibfnamefont {J.}~\bibnamefont
  {Cai}},\ and\ \bibinfo {author} {\bibfnamefont {P.}~\bibnamefont {Xue}},\
  }\bibfield  {title} {\bibinfo {title} {Non-{Hermitian} sensing in the absence
  of exceptional points},\ }\href
  {https://doi.org/10.1103/PhysRevLett.133.180801} {\bibfield  {journal}
  {\bibinfo  {journal} {Phys. Rev. Lett.}\ }\textbf {\bibinfo {volume} {133}},\
  \bibinfo {pages} {180801} (\bibinfo {year} {2024})}\BibitemShut {NoStop}%
\bibitem [{\citenamefont {Loughlin}\ and\ \citenamefont
  {Sudhir}(2024)}]{Loughlin24Jun}%
  \BibitemOpen
  \bibfield  {author} {\bibinfo {author} {\bibfnamefont {H.}~\bibnamefont
  {Loughlin}}\ and\ \bibinfo {author} {\bibfnamefont {V.}~\bibnamefont
  {Sudhir}},\ }\bibfield  {title} {\bibinfo {title} {Exceptional-point sensors
  offer no fundamental signal-to-noise ratio enhancement},\ }\href
  {https://doi.org/10.1103/PhysRevLett.132.243601} {\bibfield  {journal}
  {\bibinfo  {journal} {Phys. Rev. Lett.}\ }\textbf {\bibinfo {volume} {132}},\
  \bibinfo {pages} {243601} (\bibinfo {year} {2024})}\BibitemShut {NoStop}%
\bibitem [{\citenamefont {Zheng}\ and\ \citenamefont
  {Chong}(2025)}]{Zheng25Apr}%
  \BibitemOpen
  \bibfield  {author} {\bibinfo {author} {\bibfnamefont {X.}~\bibnamefont
  {Zheng}}\ and\ \bibinfo {author} {\bibfnamefont {Y.~D.}\ \bibnamefont
  {Chong}},\ }\bibfield  {title} {\bibinfo {title} {Noise constraints for
  nonlinear exceptional point sensing},\ }\href
  {https://doi.org/10.1103/PhysRevLett.134.133801} {\bibfield  {journal}
  {\bibinfo  {journal} {Phys. Rev. Lett.}\ }\textbf {\bibinfo {volume} {134}},\
  \bibinfo {pages} {133801} (\bibinfo {year} {2025})}\BibitemShut {NoStop}%
\bibitem [{\citenamefont {Wiersig}(2020)}]{Wiersig20NC}%
  \BibitemOpen
  \bibfield  {author} {\bibinfo {author} {\bibfnamefont {J.}~\bibnamefont
  {Wiersig}},\ }\bibfield  {title} {\bibinfo {title} {Prospects and fundamental
  limits in exceptional point-based sensing},\ }\href
  {https://doi.org/10.1038/s41467-020-16373-8} {\bibfield  {journal} {\bibinfo
  {journal} {Nat. Commun.}\ }\textbf {\bibinfo {volume} {11}},\ \bibinfo
  {pages} {2454} (\bibinfo {year} {2020})}\BibitemShut {NoStop}%
\bibitem [{\citenamefont {Yang}\ \emph {et~al.}(2026)\citenamefont {Yang},
  \citenamefont {Chu}, \citenamefont {Gong}, \citenamefont {Wang},\ and\
  \citenamefont {Cai}}]{Yang26arXiv}%
  \BibitemOpen
  \bibfield  {author} {\bibinfo {author} {\bibfnamefont {K.}~\bibnamefont
  {Yang}}, \bibinfo {author} {\bibfnamefont {Y.}~\bibnamefont {Chu}}, \bibinfo
  {author} {\bibfnamefont {M.}~\bibnamefont {Gong}}, \bibinfo {author}
  {\bibfnamefont {N.}~\bibnamefont {Wang}},\ and\ \bibinfo {author}
  {\bibfnamefont {J.}~\bibnamefont {Cai}},\ }\href
  {https://arxiv.org/abs/2603.20612} {\bibinfo {title} {Practical advantage of
  non-{Hermitian} enhanced quantum sensing}} (\bibinfo {year} {2026}),\ \Eprint
  {https://arxiv.org/abs/2603.20612} {arXiv:2603.20612 [quant-ph]} \BibitemShut
  {NoStop}%
\bibitem [{\citenamefont {Zhang}\ \emph {et~al.}(2026)\citenamefont {Zhang},
  \citenamefont {Xiao}, \citenamefont {Wang}, \citenamefont {Huang},
  \citenamefont {Yu}, \citenamefont {Zhou}, \citenamefont {He}, \citenamefont
  {Wu}, \citenamefont {Nori}, \citenamefont {Jing},\ and\ \citenamefont
  {Zhou}}]{Zhang26N}%
  \BibitemOpen
  \bibfield  {author} {\bibinfo {author} {\bibfnamefont {S.}~\bibnamefont
  {Zhang}}, \bibinfo {author} {\bibfnamefont {D.}~\bibnamefont {Xiao}},
  \bibinfo {author} {\bibfnamefont {F.}~\bibnamefont {Wang}}, \bibinfo {author}
  {\bibfnamefont {R.}~\bibnamefont {Huang}}, \bibinfo {author} {\bibfnamefont
  {L.}~\bibnamefont {Yu}}, \bibinfo {author} {\bibfnamefont {N.}~\bibnamefont
  {Zhou}}, \bibinfo {author} {\bibfnamefont {K.}~\bibnamefont {He}}, \bibinfo
  {author} {\bibfnamefont {X.}~\bibnamefont {Wu}}, \bibinfo {author}
  {\bibfnamefont {F.}~\bibnamefont {Nori}}, \bibinfo {author} {\bibfnamefont
  {H.}~\bibnamefont {Jing}},\ and\ \bibinfo {author} {\bibfnamefont
  {X.}~\bibnamefont {Zhou}},\ }\bibfield  {title} {\bibinfo {title}
  {Cusp-singularity-enhanced {C}oriolis effect for sensitive chip-scale
  gyroscopes},\ }\href {https://doi.org/10.1038/s41586-026-10565-w} {\bibfield
  {journal} {\bibinfo  {journal} {Nature}\ }\textbf {\bibinfo {volume} {653}},\
  \bibinfo {pages} {700} (\bibinfo {year} {2026})}\BibitemShut {NoStop}%
\bibitem [{\citenamefont {Wiersig}\ and\ \citenamefont
  {Rotter}(2026)}]{Wiersig26RepProgPhys}%
  \BibitemOpen
  \bibfield  {author} {\bibinfo {author} {\bibfnamefont {J.}~\bibnamefont
  {Wiersig}}\ and\ \bibinfo {author} {\bibfnamefont {S.}~\bibnamefont
  {Rotter}},\ }\bibfield  {title} {\bibinfo {title} {Fundamental limits of
  non-{Hermitian} sensing from quantum {Fisher} information},\ }\href
  {https://doi.org/10.1088/1361-6633/ae75a2} {\bibfield  {journal} {\bibinfo
  {journal} {Rep. Prog. Phys.}\ }\textbf {\bibinfo {volume} {89}},\ \bibinfo
  {pages} {067501} (\bibinfo {year} {2026})}\BibitemShut {NoStop}%
\bibitem [{\citenamefont {G\"unther}\ and\ \citenamefont
  {Samsonov}(2008)}]{Gunther08Dec}%
  \BibitemOpen
  \bibfield  {author} {\bibinfo {author} {\bibfnamefont {U.}~\bibnamefont
  {G\"unther}}\ and\ \bibinfo {author} {\bibfnamefont {B.~F.}\ \bibnamefont
  {Samsonov}},\ }\bibfield  {title} {\bibinfo {title} {Naimark-dilated
  $\mathcal{P}\mathcal{T}$-symmetric brachistochrone},\ }\href
  {https://doi.org/10.1103/PhysRevLett.101.230404} {\bibfield  {journal}
  {\bibinfo  {journal} {Phys. Rev. Lett.}\ }\textbf {\bibinfo {volume} {101}},\
  \bibinfo {pages} {230404} (\bibinfo {year} {2008})}\BibitemShut {NoStop}%
\bibitem [{\citenamefont {Braun}\ \emph {et~al.}(2018)\citenamefont {Braun},
  \citenamefont {Adesso}, \citenamefont {Benatti}, \citenamefont {Floreanini},
  \citenamefont {Marzolino}, \citenamefont {Mitchell},\ and\ \citenamefont
  {Pirandola}}]{Braun18RMP}%
  \BibitemOpen
  \bibfield  {author} {\bibinfo {author} {\bibfnamefont {D.}~\bibnamefont
  {Braun}}, \bibinfo {author} {\bibfnamefont {G.}~\bibnamefont {Adesso}},
  \bibinfo {author} {\bibfnamefont {F.}~\bibnamefont {Benatti}}, \bibinfo
  {author} {\bibfnamefont {R.}~\bibnamefont {Floreanini}}, \bibinfo {author}
  {\bibfnamefont {U.}~\bibnamefont {Marzolino}}, \bibinfo {author}
  {\bibfnamefont {M.~W.}\ \bibnamefont {Mitchell}},\ and\ \bibinfo {author}
  {\bibfnamefont {S.}~\bibnamefont {Pirandola}},\ }\bibfield  {title} {\bibinfo
  {title} {Quantum-enhanced measurements without entanglement},\ }\href
  {https://doi.org/10.1103/RevModPhys.90.035006} {\bibfield  {journal}
  {\bibinfo  {journal} {Rev. Mod. Phys.}\ }\textbf {\bibinfo {volume} {90}},\
  \bibinfo {pages} {035006} (\bibinfo {year} {2018})}\BibitemShut {NoStop}%
\bibitem [{\citenamefont {Pezz\`e}\ \emph {et~al.}(2018)\citenamefont
  {Pezz\`e}, \citenamefont {Smerzi}, \citenamefont {Oberthaler}, \citenamefont
  {Schmied},\ and\ \citenamefont {Treutlein}}]{Pezze18RMP}%
  \BibitemOpen
  \bibfield  {author} {\bibinfo {author} {\bibfnamefont {L.}~\bibnamefont
  {Pezz\`e}}, \bibinfo {author} {\bibfnamefont {A.}~\bibnamefont {Smerzi}},
  \bibinfo {author} {\bibfnamefont {M.~K.}\ \bibnamefont {Oberthaler}},
  \bibinfo {author} {\bibfnamefont {R.}~\bibnamefont {Schmied}},\ and\ \bibinfo
  {author} {\bibfnamefont {P.}~\bibnamefont {Treutlein}},\ }\bibfield  {title}
  {\bibinfo {title} {Quantum metrology with nonclassical states of atomic
  ensembles},\ }\href {https://doi.org/10.1103/RevModPhys.90.035005} {\bibfield
   {journal} {\bibinfo  {journal} {Rev. Mod. Phys.}\ }\textbf {\bibinfo
  {volume} {90}},\ \bibinfo {pages} {035005} (\bibinfo {year}
  {2018})}\BibitemShut {NoStop}%
\bibitem [{\citenamefont {Ding}\ \emph {et~al.}(2023)\citenamefont {Ding},
  \citenamefont {Wang},\ and\ \citenamefont {Chen}}]{Ding23Oct}%
  \BibitemOpen
  \bibfield  {author} {\bibinfo {author} {\bibfnamefont {W.}~\bibnamefont
  {Ding}}, \bibinfo {author} {\bibfnamefont {X.}~\bibnamefont {Wang}},\ and\
  \bibinfo {author} {\bibfnamefont {S.}~\bibnamefont {Chen}},\ }\bibfield
  {title} {\bibinfo {title} {Fundamental sensitivity limits for non-{Hermitian}
  quantum sensors},\ }\href {https://doi.org/10.1103/PhysRevLett.131.160801}
  {\bibfield  {journal} {\bibinfo  {journal} {Phys. Rev. Lett.}\ }\textbf
  {\bibinfo {volume} {131}},\ \bibinfo {pages} {160801} (\bibinfo {year}
  {2023})}\BibitemShut {NoStop}%
\bibitem [{\citenamefont {Arkhipov}\ \emph {et~al.}(2026)\citenamefont
  {Arkhipov}, \citenamefont {Nori},\ and\ \citenamefont
  {\"Ozdemir}}]{Arkhipov26Feb}%
  \BibitemOpen
  \bibfield  {author} {\bibinfo {author} {\bibfnamefont {I.~I.}\ \bibnamefont
  {Arkhipov}}, \bibinfo {author} {\bibfnamefont {F.}~\bibnamefont {Nori}},\
  and\ \bibinfo {author} {\bibfnamefont {i.~m. c.~K.}\ \bibnamefont
  {\"Ozdemir}},\ }\bibfield  {title} {\bibinfo {title} {Achieving the quantum
  {Fisher} information bound in pseudo-{Hermitian} sensors},\ }\href
  {https://doi.org/10.1103/qk5r-h851} {\bibfield  {journal} {\bibinfo
  {journal} {Phys. Rev. Lett.}\ }\textbf {\bibinfo {volume} {136}},\ \bibinfo
  {pages} {080802} (\bibinfo {year} {2026})}\BibitemShut {NoStop}%
\bibitem [{\citenamefont {Wei}\ \emph {et~al.}(2025)\citenamefont {Wei},
  \citenamefont {Xing}, \citenamefont {Fu},\ and\ \citenamefont
  {Liu}}]{Wei25arXiv}%
  \BibitemOpen
  \bibfield  {author} {\bibinfo {author} {\bibfnamefont {L.~H.}\ \bibnamefont
  {Wei}}, \bibinfo {author} {\bibfnamefont {H.~J.}\ \bibnamefont {Xing}},
  \bibinfo {author} {\bibfnamefont {L.~B.}\ \bibnamefont {Fu}},\ and\ \bibinfo
  {author} {\bibfnamefont {H.~D.}\ \bibnamefont {Liu}},\ }\href
  {https://arxiv.org/abs/2505.19079} {\bibinfo {title} {Non-{Hermitian} effects
  on the quantum parameter estimation in pseudo-{Hermitian} systems}} (\bibinfo
  {year} {2025}),\ \Eprint {https://arxiv.org/abs/2505.19079} {arXiv:2505.19079
  [quant-ph]} \BibitemShut {NoStop}%
\bibitem [{\citenamefont {Naikoo}\ \emph {et~al.}(2026)\citenamefont {Naikoo},
  \citenamefont {Chhajlany}, \citenamefont {Kołodyński},\ and\ \citenamefont
  {Miranowicz}}]{Naikoo26NJP}%
  \BibitemOpen
  \bibfield  {author} {\bibinfo {author} {\bibfnamefont {J.}~\bibnamefont
  {Naikoo}}, \bibinfo {author} {\bibfnamefont {R.~W.}\ \bibnamefont
  {Chhajlany}}, \bibinfo {author} {\bibfnamefont {J.}~\bibnamefont
  {Kołodyński}},\ and\ \bibinfo {author} {\bibfnamefont {A.}~\bibnamefont
  {Miranowicz}},\ }\bibfield  {title} {\bibinfo {title} {Precision assessment
  in non-{Hermitian} systems: a comparative study of three formalisms},\ }\href
  {https://doi.org/10.1088/1367-2630/ae46cf} {\bibfield  {journal} {\bibinfo
  {journal} {New J. Phys.}\ }\textbf {\bibinfo {volume} {28}},\ \bibinfo
  {pages} {034508} (\bibinfo {year} {2026})}\BibitemShut {NoStop}%
\bibitem [{\citenamefont {Chu}\ \emph {et~al.}(2020)\citenamefont {Chu},
  \citenamefont {Liu}, \citenamefont {Liu},\ and\ \citenamefont
  {Cai}}]{Chu20Jan}%
  \BibitemOpen
  \bibfield  {author} {\bibinfo {author} {\bibfnamefont {Y.}~\bibnamefont
  {Chu}}, \bibinfo {author} {\bibfnamefont {Y.}~\bibnamefont {Liu}}, \bibinfo
  {author} {\bibfnamefont {H.}~\bibnamefont {Liu}},\ and\ \bibinfo {author}
  {\bibfnamefont {J.}~\bibnamefont {Cai}},\ }\bibfield  {title} {\bibinfo
  {title} {Quantum sensing with a single-qubit pseudo-{Hermitian} system},\
  }\href {https://doi.org/10.1103/PhysRevLett.124.020501} {\bibfield  {journal}
  {\bibinfo  {journal} {Phys. Rev. Lett.}\ }\textbf {\bibinfo {volume} {124}},\
  \bibinfo {pages} {020501} (\bibinfo {year} {2020})}\BibitemShut {NoStop}%
\bibitem [{\citenamefont {Xiao}\ \emph {et~al.}(2019)\citenamefont {Xiao},
  \citenamefont {Wang}, \citenamefont {Zhan}, \citenamefont {Bian},
  \citenamefont {Kawabata}, \citenamefont {Ueda}, \citenamefont {Yi},\ and\
  \citenamefont {Xue}}]{Xiao19Dec}%
  \BibitemOpen
  \bibfield  {author} {\bibinfo {author} {\bibfnamefont {L.}~\bibnamefont
  {Xiao}}, \bibinfo {author} {\bibfnamefont {K.}~\bibnamefont {Wang}}, \bibinfo
  {author} {\bibfnamefont {X.}~\bibnamefont {Zhan}}, \bibinfo {author}
  {\bibfnamefont {Z.}~\bibnamefont {Bian}}, \bibinfo {author} {\bibfnamefont
  {K.}~\bibnamefont {Kawabata}}, \bibinfo {author} {\bibfnamefont
  {M.}~\bibnamefont {Ueda}}, \bibinfo {author} {\bibfnamefont {W.}~\bibnamefont
  {Yi}},\ and\ \bibinfo {author} {\bibfnamefont {P.}~\bibnamefont {Xue}},\
  }\bibfield  {title} {\bibinfo {title} {Observation of critical phenomena in
  parity-time-symmetric quantum dynamics},\ }\href
  {https://doi.org/10.1103/PhysRevLett.123.230401} {\bibfield  {journal}
  {\bibinfo  {journal} {Phys. Rev. Lett.}\ }\textbf {\bibinfo {volume} {123}},\
  \bibinfo {pages} {230401} (\bibinfo {year} {2019})}\BibitemShut {NoStop}%
\bibitem [{Note1()}]{Note1}%
  \BibitemOpen
  \bibinfo {note} {Note that non-Hermitian quantum mechanics is an effective
  theory \cite {Lee14Apr}, and post-selection is the canonical approach to
  emulating non-Hermitian dynamics.}\BibitemShut {Stop}%
\bibitem [{\citenamefont {Mostafazadeh}(2010)}]{MOSTAFAZADEH10}%
  \BibitemOpen
  \bibfield  {author} {\bibinfo {author} {\bibfnamefont {A.}~\bibnamefont
  {Mostafazadeh}},\ }\bibfield  {title} {\bibinfo {title} {Pseudo-{H}ermitian
  representation of quantum mechanics},\ }\href
  {https://doi.org/10.1142/S0219887810004816} {\bibfield  {journal} {\bibinfo
  {journal} {Int. J. Geom. Methods Mod. Phys.}\ }\textbf {\bibinfo {volume}
  {07}},\ \bibinfo {pages} {1191} (\bibinfo {year} {2010})}\BibitemShut
  {NoStop}%
\bibitem [{Note2()}]{Note2}%
  \BibitemOpen
  \bibinfo {note} {If the condition were required only for the prepared input
  $|\iota \rangle $ rather than for every input state, a unitary that maps
  $|\iota \rangle $ onto $|u\rangle \oplus 0$ with $|u\rangle =U|\psi \rangle
  /\|U|\psi \rangle \|$ would give $p_\protect \mathrm {suc}=1$. The condition
  thus selects the devices that realize $H$ from those that reproduce a single
  calibrated output.}\BibitemShut {Stop}%
\bibitem [{\citenamefont {Paige}\ and\ \citenamefont {Wei}(1994)}]{Paige94}%
  \BibitemOpen
  \bibfield  {author} {\bibinfo {author} {\bibfnamefont {C.}~\bibnamefont
  {Paige}}\ and\ \bibinfo {author} {\bibfnamefont {M.}~\bibnamefont {Wei}},\
  }\bibfield  {title} {\bibinfo {title} {History and generality of the cs
  decomposition},\ }\href
  {https://doi.org/https://doi.org/10.1016/0024-3795(94)90446-4} {\bibfield
  {journal} {\bibinfo  {journal} {Linear Algebra Appl.}\ }\textbf {\bibinfo
  {volume} {208-209}},\ \bibinfo {pages} {303} (\bibinfo {year}
  {1994})}\BibitemShut {NoStop}%
\bibitem [{\citenamefont {Braunstein}\ and\ \citenamefont
  {Caves}(1994)}]{Braunstein94May}%
  \BibitemOpen
  \bibfield  {author} {\bibinfo {author} {\bibfnamefont {S.~L.}\ \bibnamefont
  {Braunstein}}\ and\ \bibinfo {author} {\bibfnamefont {C.~M.}\ \bibnamefont
  {Caves}},\ }\bibfield  {title} {\bibinfo {title} {Statistical distance and
  the geometry of quantum states},\ }\href
  {https://doi.org/10.1103/PhysRevLett.72.3439} {\bibfield  {journal} {\bibinfo
   {journal} {Phys. Rev. Lett.}\ }\textbf {\bibinfo {volume} {72}},\ \bibinfo
  {pages} {3439} (\bibinfo {year} {1994})}\BibitemShut {NoStop}%
\bibitem [{Note3()}]{Note3}%
  \BibitemOpen
  \bibinfo {note} {Eq.~\protect \eqref {eq:kappa} presupposes $\protect
  \mathcal {F}_\protect \mathrm {H}>0$. If $\protect \mathcal {F}_\protect
  \mathrm {H}$ vanishes, $\kappa $ diverges while the product $\kappa \protect
  \mathcal {F}_\protect \mathrm {H}=\protect \mathcal {F}_\protect \mathrm
  {sel}$ stays finite, and the bound is read through this product.}\BibitemShut
  {Stop}%
\bibitem [{\citenamefont {Shi}\ \emph {et~al.}(2025)\citenamefont {Shi},
  \citenamefont {Smirnov}, \citenamefont {Shi},\ and\ \citenamefont
  {Zhang}}]{Shi25PRA}%
  \BibitemOpen
  \bibfield  {author} {\bibinfo {author} {\bibfnamefont {T.}~\bibnamefont
  {Shi}}, \bibinfo {author} {\bibfnamefont {V.}~\bibnamefont {Smirnov}},
  \bibinfo {author} {\bibfnamefont {K.}~\bibnamefont {Shi}},\ and\ \bibinfo
  {author} {\bibfnamefont {W.}~\bibnamefont {Zhang}},\ }\bibfield  {title}
  {\bibinfo {title} {Enhanced response at exceptional points in multiqubit
  systems for sensing},\ }\href {https://doi.org/10.1103/PhysRevA.111.032203}
  {\bibfield  {journal} {\bibinfo  {journal} {Phys. Rev. A}\ }\textbf {\bibinfo
  {volume} {111}},\ \bibinfo {pages} {032203} (\bibinfo {year}
  {2025})}\BibitemShut {NoStop}%
\bibitem [{\citenamefont {McDonald}\ and\ \citenamefont
  {Clerk}(2020)}]{McDonald20NC}%
  \BibitemOpen
  \bibfield  {author} {\bibinfo {author} {\bibfnamefont {A.}~\bibnamefont
  {McDonald}}\ and\ \bibinfo {author} {\bibfnamefont {A.~A.}\ \bibnamefont
  {Clerk}},\ }\bibfield  {title} {\bibinfo {title} {Exponentially-enhanced
  quantum sensing with non-{Hermitian} lattice dynamics},\ }\href
  {https://doi.org/10.1038/s41467-020-19090-4} {\bibfield  {journal} {\bibinfo
  {journal} {Nat. Commun.}\ }\textbf {\bibinfo {volume} {11}},\ \bibinfo
  {pages} {5382} (\bibinfo {year} {2020})}\BibitemShut {NoStop}%
\bibitem [{\citenamefont {Liu}\ \emph {et~al.}(2019)\citenamefont {Liu},
  \citenamefont {Yuan}, \citenamefont {Lu},\ and\ \citenamefont
  {Wang}}]{Liu20JPA}%
  \BibitemOpen
  \bibfield  {author} {\bibinfo {author} {\bibfnamefont {J.}~\bibnamefont
  {Liu}}, \bibinfo {author} {\bibfnamefont {H.}~\bibnamefont {Yuan}}, \bibinfo
  {author} {\bibfnamefont {X.-M.}\ \bibnamefont {Lu}},\ and\ \bibinfo {author}
  {\bibfnamefont {X.}~\bibnamefont {Wang}},\ }\bibfield  {title} {\bibinfo
  {title} {Quantum {Fisher} information matrix and multiparameter estimation},\
  }\href {https://doi.org/10.1088/1751-8121/ab5d4d} {\bibfield  {journal}
  {\bibinfo  {journal} {J. Phys. A Math. Theor.}\ }\textbf {\bibinfo {volume}
  {53}},\ \bibinfo {pages} {023001} (\bibinfo {year} {2019})}\BibitemShut
  {NoStop}%
\bibitem [{\citenamefont {Lee}\ \emph {et~al.}(2014)\citenamefont {Lee},
  \citenamefont {Hsieh}, \citenamefont {Flammia},\ and\ \citenamefont
  {Lee}}]{Lee14Apr}%
  \BibitemOpen
  \bibfield  {author} {\bibinfo {author} {\bibfnamefont {Y.-C.}\ \bibnamefont
  {Lee}}, \bibinfo {author} {\bibfnamefont {M.-H.}\ \bibnamefont {Hsieh}},
  \bibinfo {author} {\bibfnamefont {S.~T.}\ \bibnamefont {Flammia}},\ and\
  \bibinfo {author} {\bibfnamefont {R.-K.}\ \bibnamefont {Lee}},\ }\bibfield
  {title} {\bibinfo {title} {Local $\mathcal{P}\mathcal{T}$ symmetry violates
  the no-signaling principle},\ }\href
  {https://doi.org/10.1103/PhysRevLett.112.130404} {\bibfield  {journal}
  {\bibinfo  {journal} {Phys. Rev. Lett.}\ }\textbf {\bibinfo {volume} {112}},\
  \bibinfo {pages} {130404} (\bibinfo {year} {2014})}\BibitemShut {NoStop}%
\end{thebibliography}
\end{document}